\documentclass[
aps,
prl,
reprint,
superscriptaddress,
amsmath,
amssymb,
longbibliography,
floatfix
]{revtex4-2}

\usepackage[utf8]{inputenc}
\usepackage{amsfonts}
\usepackage{graphicx}
\usepackage{amsmath}
\usepackage{amssymb}
\usepackage[bb=px, frak=euler, scr=rsfso]{mathalpha}
\usepackage{xcolor}
\usepackage{mathrsfs}
\usepackage{isomath}
\usepackage{amsthm}
\usepackage{newtxtext,newtxmath}
\usepackage{dsfont}
\usepackage{physics}
\allowdisplaybreaks[4]
\usepackage{enumitem}
\usepackage{tikz}
\usetikzlibrary{calc,decorations.pathmorphing,decorations.pathreplacing,arrows.meta,patterns}
\usepackage{pgfplots}
\pgfplotsset{compat=1.18}
\usepgfplotslibrary{fillbetween}

\usepackage[T1]{fontenc}
\PassOptionsToPackage{colorlinks=true,linkcolor=blue!55!black,citecolor=blue!55!black,urlcolor=blue!55!black}{hyperref}
\usepackage{orcidlink}

\usepackage{bbold}
\usepackage{mathtools}
\usepackage{hyperref}
\usepackage{cleveref}

\newtheorem{theorem}{Theorem}

\newtheorem{lemma}{Lemma}
\newtheorem{proposition}{Proposition}

\crefname{equation}{Eq.}{Eqs.}
\crefname{figure}{Fig.}{Figs.}
\crefname{section}{Sec.}{Secs.}
\crefformat{section}{Sec.~#2#1#3}
\Crefformat{section}{Sec.~#2#1#3}
\crefname{theorem}{Theorem}{Theorems}
\crefname{corollary}{Corollary}{Corollaries}
\crefname{lemma}{Lemma}{Lemmas}
\crefname{proposition}{Proposition}{Propositions}
\AtBeginDocument{%
}

\renewcommand{\vec}[1]{\boldsymbol{#1}}
\renewcommand{\bm}[1]{\boldsymbol{#1}}
\renewcommand{\Tr}{\operatorname{Tr}}
\newcommand{\Cov}{\operatorname{Cov}}
\newcommand{\Var}{\operatorname{Var}}
\renewcommand{\rank}{\operatorname{rank}}

\newcommand{\iu}{\mathrm{i}}
\newcommand{\one}{\mathbb{1}}
\newcommand{\GHZ}{\mathrm{GHZ}}
\newcommand{\Rmarg}{R_{\mathrm{marg}}}
\newcommand{\EF}{E_{\mathrm F}}

\newif\ifshowchanges
\showchangestrue
\ifshowchanges

\newcommand{\redcolor}{\color{red}}
\colorlet{RED}{red}
\else

\newcommand{\redcolor}{}
\fi

\begin{document}
\title{Multiparameter Heisenberg scaling with little but high-dimensional entanglement}

\author{Shuheng Liu}
\affiliation{State Key Laboratory for Mesoscopic Physics, School of Physics, Frontiers Science Center for Nano-optoelectronics, Peking University, Beijing 100871, China}
\affiliation{Vienna Center for Quantum Science and Technology, Atominstitut, TU Wien, 1020 Vienna, Austria}

\author{Ohad Lib}
\affiliation{Max-Planck-Institut f\"{u}r Quantenoptik, 85748 Garching, Germany}
\affiliation{Munich Center for Quantum Science and Technology (MCQST), 80799 Munich, Germany}

\author{Manuel Gessner}
\affiliation{Instituto de F\'isica Corpuscular (IFIC), Universitat de Val\`encia - Consejo Superior de
Investigaciones Cient\'ificas, Parc Cient\'ific, E-46980 Paterna, Valencia, Spain}
\affiliation{Departament de Física Teòrica, UV, C/Dr Moliner 50, E-46100 Burjassot (Valencia), Spain }

\author{Qiongyi He}
\email{qiongyihe@pku.edu.cn}
\affiliation{State Key Laboratory for Mesoscopic Physics, School of Physics, Frontiers Science Center for Nano-optoelectronics, Peking University, Beijing 100871, China}
\affiliation{Collaborative Innovation Center of Extreme Optics, Shanxi University, Taiyuan, Shanxi 030006, China}

\author{Marcus Huber}
\email{marcus.huber@tuwien.ac.at}
\affiliation{Vienna Center for Quantum Science and Technology, Atominstitut, TU Wien,  1020 Vienna, Austria}
\affiliation{Institute for Quantum Optics and Quantum Information (IQOQI), Austrian Academy of Sciences, 1090 Vienna, Austria}

\author{Giuseppe Vitagliano}
\email{giuseppe.vitagliano@ific.uv.es}
\affiliation{Vienna Center for Quantum Science and Technology, Atominstitut, TU Wien, 1020 Vienna, Austria}
\affiliation{Instituto de F\'isica Corpuscular (IFIC), Universitat de Val\`encia - Consejo Superior de
Investigaciones Cient\'ificas, Parc Cient\'ific, E-46980 Paterna, Valencia, Spain}

\date{\today}

\begin{abstract}
The precision of quantum sensors can be enhanced by entanglement, whose role is well understood for the estimation of a single parameter. Many sensing tasks, however, ranging from imaging and sensor networks to multi-level atomic clocks, involve several parameters. What resources does a quantum sensor of $N$ particles need to estimate many parameters simultaneously with Heisenberg scaling, i.e., with errors that decrease as $1/N$? We show that the number of such parameters is limited by the entanglement dimensionality of the probe: if its Schmidt rank is at most $R$ across every bipartition, at most $R-1$ combinations of parameters reach Heisenberg scaling. This holds for any number of parameters and for generators that may be noncommuting and include interactions. The reason is that, at the Heisenberg scale, the quantum Fisher information matrix of such a probe is the covariance matrix of a classical random variable with at most $R$ values. The paradigmatic problem that reaches the bound is the simultaneous estimation of multiple (compatible) phases with GHZ-like probe states.
For any pure or mixed probe, the amount of entanglement, measured by the entanglement of formation, instead limits the size of the Heisenberg-scaling sensitivities, so that little but high-dimensional entanglement suffices for many parameters. In mixtures with low-dimensional entanglement, as in individual estimation, the parameters share a bounded total sensitivity, whereas higher dimensionality can give each parameter full sensitivity simultaneously.
\end{abstract}

\maketitle

\paragraph{Introduction.---}Entanglement allows quantum sensors to surpass the precision reachable with independent particles, as often quantified via the quantum Fisher information (QFI), which bounds the precision attainable asymptotically (i.e., for a diverging number of i.i.d. rounds) through the quantum Cram\'er--Rao bound (QCRB). A QFI that grows as $N^2$ with the number $N$ of particles, known as Heisenberg scaling, requires entangled probes such as the Greenberger--Horne--Zeilinger (GHZ) state~\cite{ref:PezzeSmerzi2009,ref:PezzeAtomicReview}. Consequently, one can find bounds on the QFI of states with a limited entanglement structure, which turn this connection into entanglement criteria~\cite{ref:HyllusFisherEntanglement,ref:TothFisherEntanglement,ref:HongLuoSongKSeparability,ref:RenYoungDiagrams}, which are now also applied in experiments~\cite{ref:StrobelFisher2014} (see Refs.~\cite{ref:PezzeAtomicReview,ref:TothApellanizReview,ref:FriisEntanglementCertification,ref:FrerotFadelLewensteinReview} for reviews). In particular, the QFI, and thereby the sensing precision for a single parameter, is limited by the concrete entanglement structure, which can be represented by Young diagrams~\cite{ref:SzalayStretchability,ref:RenYoungDiagrams}, and specifies how the particles split into entangled groups.

Many sensing tasks, however, involve several parameters. For example, sensor networks estimate spatially distributed fields or their linear combinations~\cite{ref:ProctorNetworkedSensors,ref:RubioLinearFunctions,ref:PezzeSmerziLocalMeasurements}, vector magnetometers and gradiometers resolve several field components~\cite{ref:BaumgratzDattaVectorField,ref:KotsiarosOlsenGeomagneticGradientTensor,ref:WoodMagneticTensorGradiometry}, multi-level clocks and molecules interrogate several transitions~\cite{ref:GolovizinSyntheticFrequency,ref:HepworthMultilevelCoherences}, and imaging and waveform sensing assign parameters to many spatial or temporal modes~\cite{ref:TsangWisemanCaves,ref:MacchiavelloMultiplePhases,ref:HumphreysMultiplePhases,ref:AlbarelliPerspective}. In the multiparameter case, the precision can then be quantified via the quantum Fisher information matrix (QFIM), which gives the matrix form of the QCRB.
Compared with the single-parameter case, multiparameter estimation is complicated by the possible incompatibility of the parameters: the optimal probes and measurements for different parameters may differ, in particular if the generators do not commute, and the QCRB cannot always be attained~\cite{ref:SzczykulskaReview,ref:RagyCompatibility,ref:AlbarelliPerspective,ref:DemkowiczBeyondQFI,ref:BelliardoIncompatibility}.
Transposing the results known for single-parameter estimation, one can then also partly describe resources for quantum-enhanced sensing in the multiparameter case. In fact, preparing the optimal probe independently for one parameter at a time allows one to reach (asymptotically in the number of rounds) Heisenberg scaling eventually for all parameters. This will then require preparing different entangled states at each set of rounds, which is in turn equivalent to preparing a {\it mixture} of structurally differently entangled states, which makes it more subtle to analyze in terms of resources.
More generally, it is known that the QFIM reveals the structure of multipartite entanglement~\cite{ref:GessnerPezzeSmerzi2018,ref:RenYoungDiagrams,ref:TianPrecursor}, and it has been recently observed that 
uncertainty relations exist between the QFIM and entanglement monotones, showing that several parameters indeed require a more intricate entanglement structure, in which the dimensionality, i.e., how many levels are entangled across bipartitions, also matters~\cite{ref:DuQFIEntanglementMonotones}.
At the same time, a parallel question that becomes relevant in this context is:
How many parameters can be estimated {\it jointly} with Heisenberg scaling, and what kind of entanglement does this require?
In fact, broadly comparing joint versus individual estimation of multiple parameters is a question that is the subject of current investigation from different perspectives~\cite{ref:HumphreysMultiplePhases,ref:VidrighinJointEstimation,ref:BaumgratzDattaVectorField,ref:KnottLocalGlobal,ref:GessnerSensorNetworks,ref:AlbarelliProbeIncompatibility,ref:GoreckiMultiplePhase}. 
Here, we tackle this question in terms of the entanglement structure of the probe state, thereby generalizing current literature by (i) adding a further {\it quantitative} layer to the relation between entanglement structure and sensing; (ii) considering a broader and more general multiparameter scenario.

Concretely, we can present our main results via a simple example. Consider a system of $N$ particles with $d$ levels each, and the task of estimating the level shifts, as in the usual Ramsey scheme. A GHZ-like state, that is, a superposition of $r$ components $|j\rangle^{\otimes N}$, in each of which all particles occupy the same level $j$, can then be considered as a useful probe state, in which the parameters are imprinted as relative phases between the components and amplified $N$ times. Since $r$ components have only $r-1$ relative phases, at most $r-1$ combinations of parameters reach Heisenberg scaling. In this example, the number $r$ of components coincides with the Schmidt rank of the state, i.e., the number of dimensions that participate in its entanglement (across all bipartitions), also known as its entanglement dimensionality~\cite{ref:TerhalHorodeckiSchmidtNumber,ref:HuberDeVicente,ref:FriisEntanglementCertification}. This idea has also been implemented in a recent experiment, in which two clock phases have been estimated jointly with a GHZ-like state of two qutrits~\cite{ref:FirstRoundManuscript}. 

Alternatively, each parameter can be estimated individually, with its own GHZ state in a fraction of the runs. This strategy also reaches Heisenberg scaling and provides a practical benchmark~\cite{ref:KnottLocalGlobal}, but it amounts to a mixed probe and is often less precise, by a constant factor, than the joint estimation of all parameters with a single probe~\cite{ref:HumphreysMultiplePhases,ref:BaumgratzDattaVectorField}. The question thus arises whether the above counting is a general law, which holds for arbitrary probes, for noncommuting generators and interactions, and more generally even when the number of parameters itself grows with $N$.

\begin{figure}[t]
\centering
\includegraphics{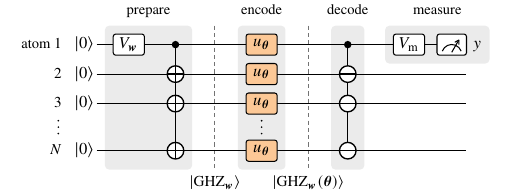}
\caption{Joint estimation of several phases with a GHZ-like probe.
A rotation $V_{\bm w}$ prepares atom~1 in $\sum_j\sqrt{w_j}|j\rangle$, and controlled shifts $|j\rangle|k\rangle\mapsto|j\rangle|k+j\bmod d\rangle$ ($\oplus$) copy its level onto all other atoms. In the resulting state $|\GHZ_{\bm w}\rangle$, the single-atom unitaries $u_{\bm\theta}=e^{-\iu\sum_\mu\theta_\mu g_\mu}$ add up to $e^{-\iu N\bm\theta\cdot\bm x_j}$ on component $j$. The inverse shifts ($\ominus$) map the components onto the levels of atom~1, which is measured in a rotated basis ($V_{\mathrm m}$) with $r$ outcomes $y$, which attains the full QFIM. 
}
\label{fig:scheme}
\end{figure}

In this Letter, we show that it is. If the Schmidt rank of a pure probe is at most $R$ across every bipartition of the particles, at most $R-1$ combinations of parameters reach Heisenberg scaling, no matter how many
parameters are encoded. This adds one more layer of quantification to the entanglement structure: it matters not only across which bipartitions a probe is entangled, but also how many dimensions are entangled across them. 
The key observation is that, at the Heisenberg scale, any fixed set of generators, even if noncommuting, acts on a given probe like commuting operators on a vanishing fraction of its particles.
These operators can act on disjoint groups of particles, while the action of the same generators can also be reproduced on the remaining particles. As a result, at the highest order in $N$,
every such probe behaves like
a superposition of at most $R$ macroscopically distinct components (i.e., as in a GHZ-like state): its QFIM is the covariance matrix of a classical random 
vector with at most $R$ values. For commuting generators, GHZ-like states
reach the bound, and all commuting phases can be read out jointly by measuring a single particle (cf.~\cref{fig:scheme}).

After that, we also show that, while the entanglement dimensionality limits the number of Heisenberg-scaling directions, the amount of entanglement, as quantified by the entanglement of formation, limits their strength, i.e.,
the sum of their $N^2$ prefactors. Many directions can thus be reached with little, but high-dimensional, entanglement. 
Finally, we show that for mixed probes, the Schmidt rank is replaced by the largest rank of the reduced states, and the bound is also robust against weak noise. Individual estimation amounts to such a mixed probe, whose components have only two-dimensional entanglement, so that its amount of entanglement limits the total strength of its Heisenberg-scaling directions to that of a single GHZ state.

\paragraph{Setting.---}We consider $N$ particles with $d$ levels each and a unitary encoding $|\psi_{\bm\theta}\rangle=U_{\bm\theta}|\psi\rangle$ of $p$ parameters $\bm\theta=(\theta_1,\ldots,\theta_p)$, at an operating point which we set to 
$\bm\theta=\bm0$ for simplicity. The generators of this encoding are given by $G_\mu=\iu U_{\bm\theta}^\dagger\partial_{\theta_\mu}U_{\bm\theta}|_{\bm\theta=\bm0}$.
After $M$ repetitions, the covariance matrix of (locally unbiased) estimators obeys the (classical and then quantum) {\it Cram\'er--Rao bound:}
\begin{equation}
\Cov(\hat{\bm\theta})\geq (M F_C[\varrho,\Pi])^{-1}\geq (M F_Q[\varrho])^{-1},
\label{eq:CRB}
\end{equation}
where $F_C[\varrho,\Pi]$ is the classical Fisher information matrix (CFIM) of the chosen measurement  $\Pi=\{\Pi_y\}$, with the outcome probabilities $p(y)=\Tr(U_{\bm\theta}\varrho U_{\bm\theta}^\dagger\Pi_y)$, and $F_Q[\varrho]$ is the QFIM calculated from the probe state $\varrho$ only. The first bound can be reached for large $M$, while
the second one can be reached for a pure probe if $\langle[G_\mu,G_\nu]\rangle_\varrho=0$ for all $\mu,\nu$~\cite{ref:PezzeOptimalMeasurements,ref:WangOptimalMeasurement}, and otherwise the Holevo bound applies~\cite{ref:RagyCompatibility,ref:AlbarelliPerspective}. For pure states, the QFIM is the covariance matrix of the generators,
\begin{equation}
[F_Q[\psi]]_{\mu\nu}=4\Cov_{\psi}(G_\mu,G_\nu),
\label{eq:PureQFIM}
\end{equation}
with $\Cov_\psi(A,B)=\frac12\langle AB+BA\rangle_\psi-\langle A\rangle_\psi\langle B\rangle_\psi$. Each normalized eigenvector $\bm u$ of $F_Q$ defines a combination $\bm u\cdot\bm\theta$ of the parameters, which is imprinted by the generator $G_{\bm u}=\sum_\mu u_\mu G_\mu$ and whose error can be as small as $1/\sqrt{M\lambda}$, where $\lambda$ is the eigenvalue. We order the eigenvalues as $\lambda_1\geq\lambda_2\geq\cdots$ and call an eigenvector a \emph{Heisenberg-scaling direction} if its eigenvalue grows as $N^2$, i.e., if $\lambda_k/N^2$ stays above a positive constant as $N$ grows. For pure probes and the generators considered below, a single measurement moreover attains the QFIM up to corrections that grow more slowly than $N^2$, even if the generators do not commute, because at the Heisenberg scale they act on the probe like commuting operators (see \cref{lem:TwoSided} below and \cref{sec:SmMeasurement} of the SM \cite{supp}). All Heisenberg-scaling directions of a pure probe can thus be estimated jointly with a single measurement.

To quantify the entanglement dimensionality of a pure state, one considers the ranks of the reduced density matrix across bipartitions. Concretely, 
across a bipartition $A|A^c$ of the particles, a pure state can be written as $|\psi\rangle=\sum_{j=1}^r s_j|a_j\rangle|b_j\rangle$, with orthonormal states $|a_j\rangle$ of $A$ and $|b_j\rangle$ of the complement $A^c$, and Schmidt coefficients $s_j>0$. The {\it Schmidt rank} $r$, which is also the rank of the reduced state $\varrho_A$, counts the dimensions that are entangled across the bipartition.
 We call the largest Schmidt rank over all bipartitions the \emph{entanglement dimensionality} $R_N$ of the probe, which reduces to the usual entanglement dimensionality for two parties and is the largest entry of the Schmidt-rank vector, extended to all bipartitions~\cite{ref:HuberDeVicente,ref:LiuCovarianceDimensionality}.

We first make the counting of the introduction precise for identical commuting single-particle generators, $G_\mu=\sum_ng_{\mu,n}$ with $g_{\mu,n}=g_\mu$. Let $|0\rangle,\ldots,|r-1\rangle$ be common eigenvectors of the $g_\mu$, with the eigenvalues $\bm x_j=(x_{1,j},\ldots,x_{p,j})$. The GHZ-like probe
\begin{equation}
|\GHZ_{\bm w}\rangle=\sum_{j=0}^{r-1}\sqrt{w_j}\,|\bar j\rangle,\qquad |\bar j\rangle=|j\rangle^{\otimes N},
\label{eq:GHZ}
\end{equation}
with weights $w_j>0$, $\sum_jw_j=1$, is prepared by rotating one particle and copying its level onto all others [\cref{fig:scheme}]. 

The probe~\eqref{eq:GHZ} has Schmidt rank $r$ across every bipartition, with squared Schmidt coefficients $w_j$, and its QFIM is
\begin{equation}
F_Q=4N^2\sum_{j=0}^{r-1}w_j(\bm x_j-\bar{\bm x})(\bm x_j-\bar{\bm x})^{\mathsf T},
\label{eq:GHZQfim}
\end{equation}
where $\bar{\bm x}=\sum_jw_j\bm x_j.$
Indeed, \cref{eq:GHZ} is a Schmidt decomposition for every bipartition, and, by \cref{eq:PureQFIM}, the QFIM is $4N^2$ times the covariance matrix $\Cov_{\bm w}(\bm x)$ of a classical random vector that takes the values $\bm x_j$ with probabilities $w_j$.
Its rank is at most $r-1$ (See SM \cite{supp}), hence at most $r-1$ eigenvalues of $F_Q$ grow as $N^2$, and exactly $r-1$ if the points $\bm x_j$ do not lie in a common plane of dimension $r-2$. As an example, consider qutrits whose levels $|1\rangle$ and $|2\rangle$ acquire the phases $\theta_1$ and $\theta_2$ relative to $|0\rangle$, as in a clock that interrogates two transitions. The generators are the level populations, $g_\mu=|\mu\rangle\langle\mu|$ with $\mu=1,2$, so that $\bm x_0=(0,0)$, $\bm x_1=(1,0)$, and $\bm x_2=(0,1)$. By
\cref{eq:GHZQfim}, $\det(F_Q/N^2)=16w_0w_1w_2$, which vanishes if one weight vanishes: two components form a (possibly unbalanced) GHZ state with a single Heisenberg-scaling direction, while three components give two Heisenberg-scaling directions.

We now extend the discussion by allowing generators that differ from particle to particle, do not commute, or include interactions. We write each generator as a sum of terms $g_{\mu,X}$ that act on groups $X$ of particles,
\begin{equation}
G_\mu=\sum_{X}g_{\mu,X},
\label{eq:Encoding}
\end{equation}
and assume that the total coupling of every particle is bounded,
\begin{equation}
\sum_{X\ni n}\|g_{\mu,X}\|\leq J\qquad\text{for all }\mu\text{ and all particles }n,
\label{eq:LoadBound}
\end{equation}
where $\|\cdot\|$ is the largest absolute eigenvalue. For single-particle generators, $G_\mu=\sum_ng_{\mu,n}$, this simply means $\|g_{\mu,n}\|\leq J$. For pair interactions, it bounds the total coupling of each particle, which covers finite-range, summable long-range, and all-to-all interactions with the usual $1/N$ normalization (SM). 
Concrete examples include the Ising-chain interaction and transverse-field coupling operators
$G_{\mathrm{int}}=\sum_{i=1}^{N-1}\sigma_i^x\sigma_{i+1}^x$ and
$G_B=\sum_{i=1}^{N}\sigma_i^z$~\cite{ref:SkotiniotisIsing2015},
magnetic-field components
$G_{B_\alpha}=\frac{1}{2}\sum_{i=1}^{N}\sigma_i^\alpha$
($\alpha=x,y,z$)~\cite{ref:BaumgratzDattaVectorField},
and spatially resolved field phases
$G_{\phi_k}=\frac{1}{2}\sum_{j=1}^{n_k}\sigma^z_{k,j}$
($k=1,2$)~\cite{ref:ProctorNetworkedSensors}.
\Cref{eq:LoadBound} ensures that $\|G_\mu\|\leq NJ$, so that $N^2$ is the natural scale of the QFIM.

We also ask whether the number of Heisenberg-scaling directions can grow with $N$ if the number of parameters does. We therefore require the bounded coupling also for the generator $G_{\bm u}=\sum_\mu u_\mu G_\mu$ of every normalized combination $\bm u\cdot\bm\theta$ of the parameters, with $\|\bm u\|=1$,
\begin{equation}
\sum_{X\ni n}\Bigl\|\sum_\mu u_\mu g_{\mu,X}\Bigr\|\leq J\qquad\text{for all particles }n\text{ and all }\bm u.
\label{eq:DirectionalLoadBound}
\end{equation}
This condition is unchanged by rotations of the parameters and, for a fixed number $p$ of parameters, follows from \cref{eq:LoadBound} with $J$ replaced by $\sqrt pJ$. We discuss these conditions in the SM (\cite{supp} \cref{sec:SmPrelim})
and explain why bounds on the norms of the generators alone would not suffice. Moreover, in the SM we extend our results to couplings that grow with $N$.

\paragraph{Main results.---}
For a sequence of probe states with increasing $N$,
we assume that the entanglement dimensionality remains bounded, $R_N\leq R$ for all $N$. This holds, e.g., for every superposition of $R$ product states, such as GHZ-like states with $r\leq R$ components. The structure of \cref{eq:GHZQfim} turns out to be universal. First, we observe this for pure probe states below. Mixed probes are treated in \cref{prop:Mixed} (End Matter).

\begin{theorem}[Dimension bound]
\label{thm:Main}
Let the generators of a fixed number $p$ of parameters obey \cref{eq:LoadBound}, and let the probe be a pure state $\ket{\psi_N}$ whose Schmidt rank is at most $R$ across every bipartition. Then, for large $N$, the QFIM behaves as in \cref{eq:GHZQfim}
with $r\leq R$, up to order $o(N^2)$.
Hence at most $R-1$ eigenvalues of $F_Q[\psi_N]$ grow as $N^2$. If the generators obey \cref{eq:DirectionalLoadBound}, this bound holds for any number of parameters, also if it grows with $N$: for every $c>0$, at most $R-1$ eigenvalues of $F_Q$ exceed $cN^2$ once $N$ is large enough.
\end{theorem}

Here, $o(N^2)$ denotes corrections that grow more slowly than $N^2$, and the weights and points may depend on $N$.
Equivalently, $K$ Heisenberg-scaling directions require an entanglement dimensionality of at least $K+1$ {\it across at least one bipartition}. 
In particular, under \cref{eq:DirectionalLoadBound}, the number of Heisenberg-scaling directions thus cannot grow with $N$, however small the threshold $c$.
This bound and those below extend to couplings that grow with $N$, as in unnormalized all-to-all interactions and nonlinear collective encodings~\cite{ref:BoixoGeneralizedLimits,ref:PezzeAtomicReview,ref:ImaiNonlinearMetrology}, where the QFI can scale faster than $N^2$ even for product states~\cite{ref:BoixoProductStates,ref:BoixoDynamicsEntanglement}. Once each generator is rescaled to a bounded coupling per particle, the entanglement dimensionality again limits the number of Heisenberg-scaling directions (SM).

\begin{figure}[t]
\centering
\begin{tikzpicture}[every node/.style={anchor=north west,inner sep=0pt,outer sep=0pt}]
\node (a) {\includegraphics[width=\columnwidth]{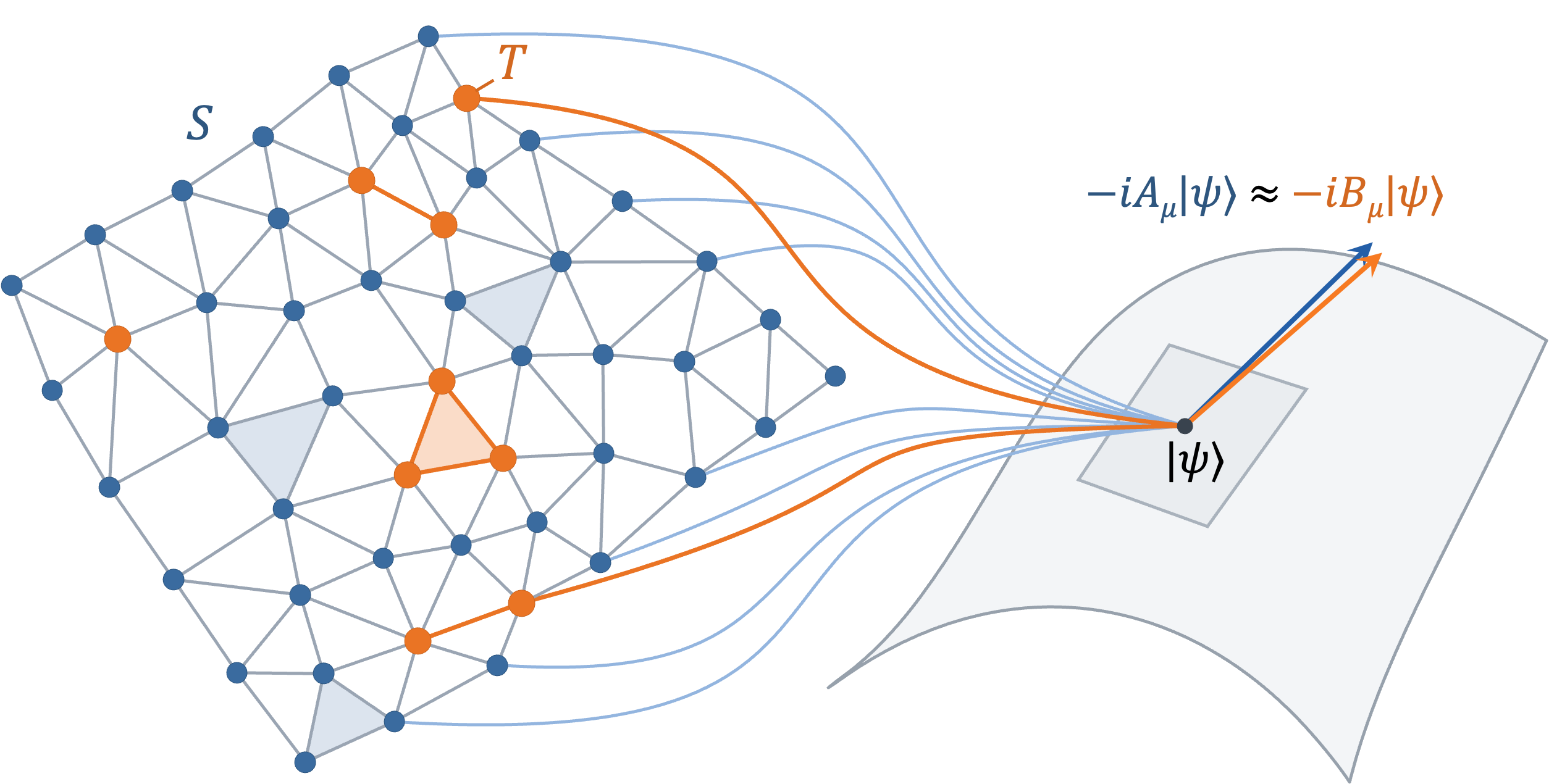}};
\node (b) at ([yshift=-2mm]a.south west) {\includegraphics{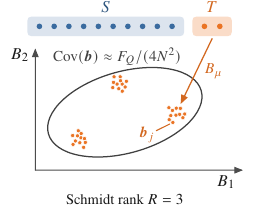}};
\node (c) at (b.north east) {\includegraphics{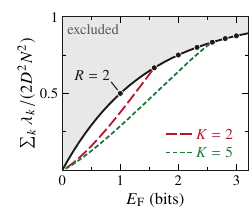}};
\node[font=\small\bfseries] at (a.north west) {(a)};
\node[font=\small\bfseries] at (b.north west) {(b)};
\node[font=\small\bfseries] at (c.north west) {(c)};
\end{tikzpicture}
\caption{Ideas behind the results. (a)~Two-sided representation of \cref{lem:TwoSided}. The particles are partitioned into $S$ (blue) and $T$ (orange). Points, links, and triangles represent interaction terms (SM). The two arrows at $|\psi\rangle$ show the nearly identical first-order state changes generated by $A_\mu$ and $B_\mu$. (b)~
\Cref{lem:TwoSided,thm:Main}: commuting operators $B_\mu$ on a small group $T$ split the probe into components, whose values $\bm b_j$ form at most $R$ clusters; the ellipse depicts $F_Q/(4N^2)$.
(c)~\Cref{thm:Amount}: GHZ-like states with equal weights on the vertices of a regular simplex (dots) reach the bound (line); the weights $1-\delta$ and $\delta/K$ ($K$ times) on the same simplex (dashed) keep $K$ directions as $\EF\to0$.}
\label{fig:ideas}
\end{figure}

A many-body encoding may involve the entire system of particles. At the Heisenberg scale, however, the first-order changes that it induces in a given probe state can be reproduced by operators on a vanishing fraction of the particles. Even if the original generators do not commute, the operators $B_\mu$ for different parameters can act on disjoint groups of particles and thus commute exactly. The same state changes can also be reproduced by operators $A_\mu$ on the remaining particles. For pure probes, the normalized QFIM $F_Q/N^2$ depends
only on the vectors $H_\mu|\psi\rangle$, where $H_\mu=G_\mu/N$. 
It therefore suffices to find commuting operators $B_\mu$ that generate nearly the same vectors, i.e., a commuting encoding that departs only slightly from the original one on the probe.
The proofs of \cref{thm:Main,thm:Amount} (Appendix~A and SM \cite{supp}) rest on the following lemma, which 
provides such operators and represents the encoding redundantly on the two sides of a bipartition~[\cref{fig:ideas}(a)].

\begin{lemma}[Two-sided representation]
\label{lem:TwoSided}
Let the generators of a fixed number $p$ of parameters obey \cref{eq:LoadBound}, and let $N$ be large. For every probe $|\psi\rangle$, there are a group $T$
that contains a vanishing fraction of the particles, commuting operators $B_\mu$ on disjoint parts of $T$, and operators $A_\mu$ on the other particles $S$, all with norms of at most $J$, such that $\|A_\mu-H_\mu\|$ and $\|(B_\mu-H_\mu)|\psi\rangle\|$ vanish as $N$ grows.
\end{lemma}

For any prescribed accuracy at the Heisenberg scale, the number of particles in $T$ needed to reproduce the action of the normalized generators on the probe can be bounded independently of $N$, provided that the system is sufficiently large. 
We present the proof of this statement in the SM \cite{supp}, \cref{sec:SmBranches}. From this, we obtain a construction of operators that act on either side of the bipartition $S|T$ like the
normalized generators. In particular, on the small side $T$ the operators $B_\mu$ all commute with each other, while $A_\mu$ omits the terms of $H_\mu$ that involve $T$, which changes $H_\mu$ by at most $J|T|/N$. The operator $B_\mu$ is an average of
a growing number of selected and suitably reweighted terms of $H_\mu$. 
By suitably reweighting the terms of $H_\mu$, we express it as a weighted average of operators with bounded norms. We can then approximate this average using only a small selection of terms, while controlling both the approximation error on the probe and the number of particles involved, 
whatever the correlations in the probe, so that the resulting $B_\mu$ acts on the probe almost like $H_\mu$. Choosing the terms of different parameters on different particles makes the $B_\mu$ commute.

The side $T$ yields a classical picture of the encoding, and the side $S$ relates it to entanglement.
In a common eigenbasis $|j\rangle_T$ of the $B_\mu$, with the eigenvalues $\bm b_j=(b_{1,j},\ldots,b_{p,j})$, the probe splits into components,
\begin{equation}
|\psi\rangle=\sum_j\sqrt{\pi_j}\,|\phi_j\rangle_S|j\rangle_T,
\label{eq:Branches}
\end{equation}
with weights $\pi_j$ and normalized states $|\phi_j\rangle$ of $S$. Since $H_\mu|\psi\rangle\approx B_\mu|\psi\rangle$, the matrix $F_Q/(4N^2)$ approaches the covariance matrix of the values $\bm b_j$ with the probabilities $\pi_j$, for every probe: at the Heisenberg scale, the probe behaves like a superposition of components in which the normalized generators take the definite values $\bm b_j$, just as commuting generators do in the components of a GHZ-like state~[\cref{fig:ideas}(b)].

Since also $H_\mu|\psi\rangle\approx A_\mu|\psi\rangle$, these values are recorded on $S$ as well: $A_\mu|\phi_j\rangle\approx b_{\mu,j}|\phi_j\rangle$, except in components of small total weight.
Conditional states with values $\bm b_j$ that remain separated become orthogonal on $S$ as $N$ grows. Such values can thus be distinguished on both sides of $S|T$~\cite{ref:RiedelRedundantRecords}.
Heisenberg scaling in $K$ directions thus requires at least $K+1$ such well-separated values $\bm b_j$ with nonvanishing probabilities, and hence at least $K+1$ nearly orthogonal states $|\phi_j\rangle$ on $S$. This requires a Schmidt rank of at least $K+1$ across $S|T$, since all
states $|\phi_j\rangle$ lie in the support of the reduced state of the probe on $S$, whose dimension is the Schmidt rank across $S|T$. 
If the Schmidt rank is at most $R$, the distribution of $\bm b_j$ therefore concentrates around at most $R$ points as $N$ grows. As in the GHZ-like case, this gives at most $R-1$ Heisenberg-scaling directions (Appendix~A and SM \cite{supp}).

The bound is tight because, for suitable commuting generators, the GHZ-like states of \cref{eq:GHZ} on $K+1$ levels already give $K$ Heisenberg-scaling directions and thus reach multiparameter Heisenberg scaling with the minimum entanglement dimensionality required by \cref{thm:Main}.
The same holds for interactions among a fixed number of particles (SM).
For the population generators $G_\mu=\sum_n|\mu\rangle_n\langle\mu|$ of $K\leq d-1$ levels ($\mu=1,\ldots,K$), optimal probes are of the form \eqref{eq:GHZ} with $w_k=\delta/K$ for $k=1,\ldots,K$ and $w_0=1-\delta$ if all phases are treated with equal importance (SM). Every $0<\delta<1$ gives $K$ Heisenberg-scaling directions, and the best value of $\delta$ depends on how the different directions are weighted: e.g., $\delta=1/2$ maximizes the smallest eigenvalue of $F_Q$, and $\delta=\sqrt K/(1+\sqrt K)$ minimizes the sum of the variances of all phases~\cite{ref:HumphreysMultiplePhases}.
All $K$ phases can moreover be read out jointly at every $N$: after undoing the preparation, a measurement of the first particle in a suitable basis has a CFIM equal to the full QFIM (\cref{fig:scheme} and SM \cite{supp}). This readout is not restricted to population generators: it applies to every GHZ-like probe~\eqref{eq:GHZ} whose components are joint eigenstates of the generators.

We now turn from the number of Heisenberg-scaling directions to their strength.
For $|\GHZ_{\bm w}\rangle$ with these weights, the squared Schmidt coefficients are $1-\delta$ and $\delta/K$ ($K$ times) across every bipartition, so that the entanglement entropy $E=h(\delta)+\delta\log_2K$, with the binary entropy $h(t)=-t\log_2t-(1-t)\log_2(1-t)$, vanishes for $\delta\to0$, while all $K$ directions remain. What vanishes with $\delta$ are their $N^2$ prefactors, and this is general. 
Therefore, measuring entanglement with a continuous function (rather than just with the dimensionality) via these entropies shows that an infinitesimal amount is sufficient for the joint estimation of all parameters. This statement can also be extended to mixed states via the convex roof,
i.e., quantifying entanglement via the smallest average entanglement entropy of pure states that form the mixture~\cite{ref:BennettMixedStateEntanglement}. This is called {\it entanglement of formation}, and we denote by $\EF(\varrho)$ its largest value across all bipartitions of a (mixed) quantum state $\varrho$. We can then make this statement more concrete as follows.

\begin{theorem}[Amount of entanglement]
\label{thm:Amount}
Let the generators obey \cref{eq:LoadBound} for a fixed number of parameters, or \cref{eq:DirectionalLoadBound}. For every probe, pure or mixed, and every fixed $K$,
\begin{equation}
\sum_{k=1}^K\lambda_k(F_Q[\varrho])\leq2D^2N^2\bigl(1-2^{-\EF(\varrho)}\bigr)+o(N^2) ,
\label{eq:MasterInequality}
\end{equation}
where $D$ denotes the largest difference between two eigenvalues of $G_{\bm u}/N$ for any unit vector $\bm u$ and any $N$.
\end{theorem}

Here, the strength of the encoding is quantified by the spread $D$ of the eigenvalues of the normalized generators. For example, $D=1$ for a single population, and in general in our setting we have $D\leq2\sqrt pJ$ due to \cref{eq:LoadBound}, and $D\leq2J$ under \cref{eq:DirectionalLoadBound}. See also \cref{sec:SmPrelim,sec:SmPrefactors} of the SM \cite{supp} for more details and a formal proof of this statement.

Intuitively, for pure probes of bounded entanglement dimensionality, this follows from the picture behind \cref{thm:Main}. Taking the sum of the eigenvalues of the QFIM, which by \cref{thm:Main} corresponds to $4N^2$ times the covariance matrix of a classical random vector, we get $4N^2$ times its total variance
$\sum_jw_j\|\bm x_j-\bar{\bm x}\|^2=\frac12\sum_{i,j}w_iw_j\|\bm x_i-\bm x_j\|^2$, which is then bounded by
$1-\sum_jw_j^2$ times $D^2/2$, i.e., half the squared largest spread of the normalized generators' eigenvalues. Since $\sum_jw_j^2$ is bounded from below by the purity of a reduced state of the probe, up to vanishing corrections (Appendix~A), it is at least $2^{-\EF(\psi)}$ for a pure probe. The statement for mixed probes follows from convexity (cf.~\cref{sec:SmPrefactors} of the SM \cite{supp}). Once again, \cref{eq:MasterInequality} is saturated, for suitable generators, by
GHZ-like states with $K+1$ equal weights
(see \cref{fig:ideas}(c) and \cref{sec:SmPrefactors} of the SM \cite{supp}).
The amount of entanglement thus limits the sum of the $N^2$ prefactors of the QFIM, whereas the entanglement dimensionality limits their number, which leads us to conclude that many Heisenberg-scaling directions can be reached with little, but high-dimensional, entanglement.

\begin{figure}[t]
\centering
\includegraphics[width=\columnwidth]{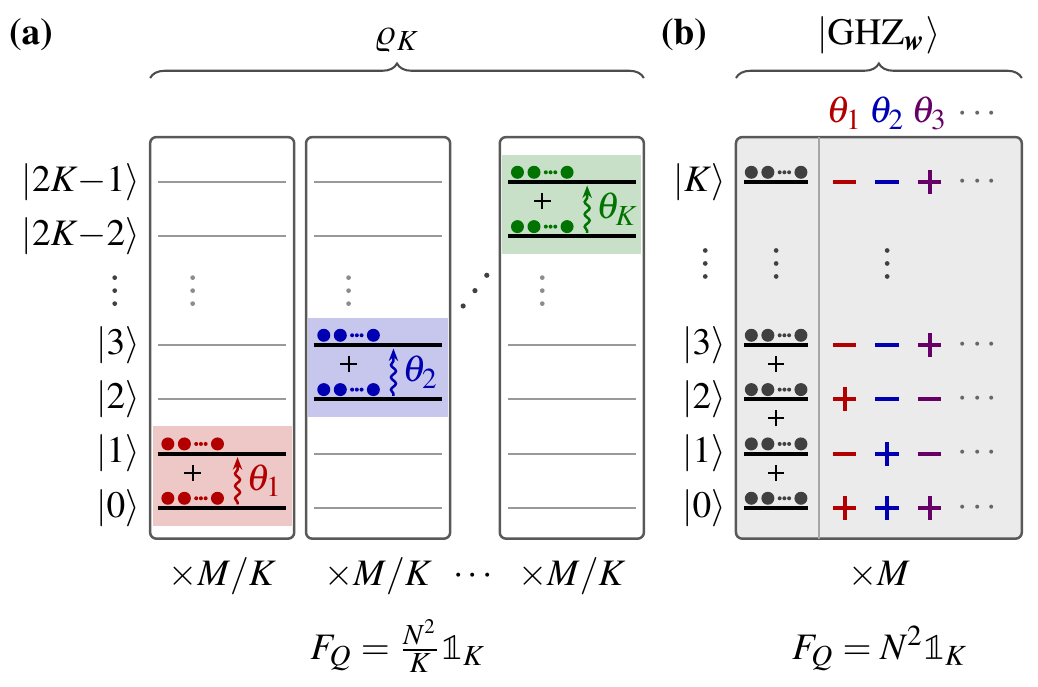}
\caption{Individual and joint estimation of $K$ parameters in $M$ runs. (a)~Individual estimation. Each parameter $\theta_\mu$ is the relative phase of its own pair of levels and is estimated with a GHZ state on this pair in $M/K$ runs, which is equivalent to the mixture $\varrho_K$ of \cref{eq:GHZMixture} in every run. The components have entanglement dimensionality two, and the $K$ Heisenberg-scaling directions share the strength of one GHZ state. (b)~Joint estimation. Every run uses the GHZ-like state $|\GHZ_{\bm w}\rangle$ with equal weights $w_j=1/(K+1)$ on $K+1$ levels. Each parameter $\theta_\mu$ is the relative phase between the levels marked $+$ and those marked $-$ in its column (see SM \cite{supp}). The entanglement dimensionality $K+1$, the smallest that allows $K$ directions in a pure probe (\cref{thm:Main}), gives every direction the strength of a GHZ state. The QFIM per run is given below each panel.}
\label{fig:comparison}
\end{figure}

\paragraph{Conclusions for mixed probes.---}
\leavevmode For a pure probe, the Schmidt rank is both the rank of the reduced states and the number of entangled dimensions. For mixed probes, these notions differ. The former limits the number of Heisenberg-scaling directions, and the latter limits their total strength.
The Schmidt number, i.e., the smallest $R$ such that the probe is a mixture of pure states of Schmidt rank at most $R$~\cite{ref:TerhalHorodeckiSchmidtNumber}, does not limit the number of Heisenberg-scaling directions, since different components of a mixture can sense different parameters. This is the case in the individual estimation of $K$ phases, in which each phase $\theta_\mu$ is the relative phase of its own pair of levels and is estimated with the GHZ state $|\phi_\mu\rangle=(|\overline{2\mu-2}\rangle+|\overline{2\mu-1}\rangle)/\sqrt2$ on this pair in a fraction $1/K$ of the runs [\cref{fig:comparison}(a)]. This is equivalent to using in every run the equal mixture
\begin{equation}
\varrho_{K}=\frac1K\sum_{\mu=1}^K|\phi_\mu\rangle\langle\phi_\mu|.
\label{eq:GHZMixture}
\end{equation}
This mixture has Schmidt number two across every bipartition, but $K$ Heisenberg-scaling directions, one for each pair (SM). The number of directions is instead limited by the marginal rank $\Rmarg(\varrho)$, the largest rank of the reduced states $\varrho_A$ of all groups $A$ of particles, including $\varrho$ itself. In particular, for
$\varrho_K$, we have $\Rmarg=2K$, which allows for up to $2K-1$ Heisenberg-scaling directions, in agreement with its $K$ directions. However, each direction has the strength of a single GHZ state times the probability $1/K$ of its component. The directions thus share the strength of one GHZ state, and a component with a small probability would add only a weak direction (SM). In joint estimation with the GHZ-like state of equal weights on $K+1$ levels, instead, every direction can have the strength of a GHZ state [\cref{fig:comparison}(b)], at the price of an entanglement dimensionality of $K+1$.

Thus, whereas the number of Heisenberg-scaling directions of a mixed probe is limited only by the rank of its reduced states, as in individual estimation, \cref{thm:Amount} still limits their prefactors in terms of the Schmidt number. Since the entanglement of formation is at most $\log_2R$ if the Schmidt number is at most $R$~\cite{ref:TerhalHorodeckiSchmidtNumber}, the sum of the $N^2$ prefactors is then at most $2D^2(1-1/R)$, and individual estimation, with $R=2$, saturates this bound. Similarly, a bound in terms of the fidelity $F$ with a pure state of entanglement dimensionality at most $R$ follows from \cref{thm:Main} and the continuity of the QFI~\cite{ref:AugusiakAsymptoticEntanglement}: the $R$th eigenvalue of $F_Q$ is at most $4D^2N^2(1-F)$, up to $o(N^2)$, so that weak noise cannot create additional Heisenberg-scaling directions of fixed strength. The formal statements and their proofs are given in \cref{prop:Mixed} of the End Matter.

\paragraph{Discussion.---}
We have shown that the entanglement dimensionality of a probe limits the number of parameter combinations that can be estimated with Heisenberg scaling, whereas the entanglement of formation limits their prefactors, in a totally general setting independent of the commutativity, symmetry, and interactions of the generators. This extends the connection between multiparameter estimation and higher-dimensional entanglement, known for special cases of finite systems~\cite{ref:DuQFIEntanglementMonotones,ref:FirstRoundManuscript}, to probes of any size. Our result also adds a quantitative layer to the bounds based on the entanglement structure~\cite{ref:HyllusFisherEntanglement,ref:TothFisherEntanglement,ref:HongLuoSongKSeparability,ref:RenYoungDiagrams}: these bounds detect across which bipartitions a probe is entangled, whereas the number of Heisenberg-scaling directions detects how many dimensions are entangled across them. Moreover, our bounds compare joint and individual estimation in terms of entanglement quantifiers. Individual estimation corresponds to a mixed probe whose components are GHZ states with one ebit of entanglement, so that, by \cref{thm:Amount}, its directions share the strength of a single GHZ state. Joint estimation of $K$ parameters instead requires a pure probe of entanglement dimensionality at least $K+1$ (\cref{thm:Main}) and, with $\log_2(K+1)$ ebits, can give every direction this strength (cf.~\cref{fig:comparison}).

Complementarily, from the point of view of entanglement quantification, our bounds provide operational entanglement tests that do avoid state tomography and complement fidelity-based witnesses of the entanglement dimensionality~\cite{ref:BavarescoTwoBases,ref:FriisEntanglementCertification}. Since $F_C[\varrho,\Pi]\leq F_Q[\varrho]$, it suffices to observe $K$ eigenvalues of a measured CFIM that grow as $N^2$ when the number of particles is varied. The CFIM can be estimated from the response of the measured distribution to small changes of the parameters~\cite{ref:StrobelFisher2014}. By
\cref{prop:Mixed}(iii), this certifies, robustly against noise, that the probe is far from all pure states of entanglement dimensionality $K$ or less.
Quantitatively, if $K$ eigenvalues of $F_Q$ exceed $cN^2$,
its fidelity with every such state is at most $1-c/(4D^2)$ for large $N$, up to corrections that vanish as $N$ grows.
The size of the eigenvalues certifies its entanglement of formation through \cref{eq:MasterInequality}. In particular, $K$ eigenvalues above $cN^2$ certify that $\EF$ is at least $-\log_2[1-Kc/(2D^2)]$ for large $N$, also for a noisy probe.

Besides GHZ-like states of multi-level atoms, multimode NOON-like states of photons~\cite{ref:HumphreysMultiplePhases} or Bose--Einstein condensates~\cite{ref:WangWeightedCat}, which take the form of \cref{eq:GHZ} in first quantization, reach the dimension bound, and \cref{eq:MasterInequality} for suitable combinations of the phases (SM).
 In tweezer arrays of multi-level atoms~\cite{ref:FinkelsteinTweezerClocks,ref:EveredParallelGates,ref:AmmenwerthTripleMagicQutrit,ref:TaoFineStructureGates}, the protocol of \cref{fig:scheme} requires controlled-shift gates from one atom to all others
and full $\mathrm{SU}(r)$ control of a single atom for the final measurement~\cite{ref:QutritSU3Control,ref:AmmenwerthTripleMagicQutrit}. A version of our bounds for finite $N$ would turn this scaling test into a certificate at a single particle number.

\vspace{2mm}
{\bf Acknowledgments.---} 
This work was supported by
the National Natural Science Foundation of China (No. 12125402, No. 12534016, and No. 12405005),
the Beijing Natural Science Foundation (Grant No. Z240007), and
the Austrian Science Fund (FWF)  [\href{https://doi.org/10.55776/P35810}{10.55776/P35810}], [\href{https://doi.org/10.55776/P36633}{10.55776/P36633}]. 
S.L. acknowledges the China Postdoctoral Science Foundation (No. 2023M740119).
O.L. acknowledges funding from the European Union's Horizon Europe research and innovation programme under the Marie Sk\l{}odowska-Curie grant agreement No.~101276098.
M.H. acknowledges funding from the European Research Council (Consolidator grant ‘Cocoquest’ 101043705).
G.V. also acknowledges support from the Grant No. RYC2024-048278-I funded by MCIU/AEI/10.13039/501100011033 and FSE+.

We acknowledge the use of AI-based tools for language editing, 
for AI-assisted preparation of the illustrative figures, and for supplementary verification of the derivations. The scientific questions, results, proofs, and conclusions are the authors' own, and the authors take full responsibility for the content of this paper.

\bibliography{reference}

\medskip
\begin{center}\textbf{End Matter}\end{center}

\paragraph{Appendix A: Sketch of the proof of Theorem~1.}
To prove \cref{thm:Main}, we note that all $|\phi_j\rangle$ lie in the support of the reduced state of $S$, which has at most $R$ dimensions~[cf.~\cref{fig:ideas}(b)]. Since $A_\mu|\phi_j\rangle\approx b_{\mu,j}|\phi_j\rangle$, conditional states with well-separated values are nearly orthogonal, so that, up to a vanishing probability, the values $\bm b_j$ form at most $R$ clusters, around points $\bm x_j$ within a distance $D$ of each other, up to $o(1)$. On the components of \cref{eq:Branches}, grouped by cluster with the cluster probabilities $w_j$ as weights, the normalized generators act like commuting operators with the joint eigenvalues $\bm x_j$. At the Heisenberg scale, the probe is thus equivalent to a GHZ-like state with at most $R$ components,
which gives \cref{eq:GHZQfim} up to order $o(N^2)$, with $\sum_jw_j^2$ not smaller than the purity of the reduced state of $S$, up to $o(1)$ (SM). Since the argument depends on the probe and the generators only through the constants $R$, $p$, and $J$, it applies to the $R$ combinations of generators along the leading eigenvectors of $F_Q$, which obey \cref{eq:LoadBound} if \cref{eq:DirectionalLoadBound} holds. This proves the bound for any number of parameters.
See also \cref{sec:SmMainProof} of the SM \cite{supp} for further details and a more formal proof.

\paragraph{Appendix B: Mixed and noisy probes.}
The statements on mixed and noisy probes in the main text are summarized as follows.
\begin{proposition}[Mixed and noisy probes]
\label{prop:Mixed}
Assume the generators of a fixed number $p$ of parameters obey \cref{eq:LoadBound}, then:
\begin{itemize}
    \item[(i)]~If the marginal rank of the probe is at most $R$ for all $N$, at most $R-1$ eigenvalues of $F_Q$ grow as $N^2$.
    \item[(ii)]~If the Schmidt number of the probe is at most $R$ across every bipartition, $\sum_{k=1}^K\lambda_k(F_Q)\leq2D^2N^2(1-1/R)+o(N^2)$ for every fixed $K$.
    \item[(iii)]~If the probe has the fidelity $F$ with a pure state of entanglement dimensionality at most $R$, $\lambda_R(F_Q)\leq4D^2N^2(1-F)+o(N^2)$.
\end{itemize}
Under \cref{eq:DirectionalLoadBound},
all three statements hold for any number of parameters.
\end{proposition}

Part (i) follows from \cref{thm:Main} applied to a purification of $\varrho$. If the purifying system is treated as an additional party, the Schmidt rank of the purification across any bipartition is the rank of a reduced state of $\varrho$, and its QFIM, $4\Cov_\varrho(G_\mu,G_\nu)$, is at least $F_Q[\varrho]$~\cite{ref:LiuQFIMReview,ref:TothPetzVariance}.
Part~(ii) follows from \cref{thm:Amount}, since $\EF\leq\log_2R$ if the Schmidt number is at most $R$~\cite{ref:TerhalHorodeckiSchmidtNumber}.
A pure probe concentrates this total on at most $R-1$ directions (\cref{thm:Main}), whereas a mixed probe can share it among more.
However, for such
probes it still holds that $\lambda_K(F_Q)\leq(2D^2/K)(1-1/R)N^2+o(N^2)$, and
the mixture in~\eqref{eq:GHZMixture} reaches both bounds with equality (cf.~SM \cite{supp}).

Since generic noise gives all reduced states full rank, part (i) mainly identifies the property that controls the number of directions, whereas part
(iii) quantifies the effect of noise. It holds because a standard deviation changes only slightly if the state changes slightly~\cite{ref:AugusiakAsymptoticEntanglement,ref:RezakhaniQFIContinuity}: applied to the generators $G_{\bm u}$, this gives $\sqrt{\lambda_{R}(F_Q[\varrho])}\leq\sqrt{\lambda_{R}(F_Q[\phi])}+2DN\sqrt{1-F}$ for every pure state $\phi$ with the fidelity $F=\langle\phi|\varrho|\phi\rangle$ (SM), where
 $\lambda_{R}(F_Q[\phi])$ grows more slowly than $N^2$ by \cref{thm:Main} if $\phi$ has entanglement dimensionality at most $R$. Weak noise thus cannot create additional Heisenberg-scaling directions of fixed strength.

\clearpage
\onecolumngrid
\setcounter{equation}{0}
\renewcommand{\theequation}{S\arabic{equation}}
\renewcommand{\theHequation}{S\arabic{equation}}
\setcounter{figure}{0}
\renewcommand{\thefigure}{S\arabic{figure}}
\renewcommand{\theHfigure}{S\arabic{figure}}
\setcounter{section}{0}
\setcounter{secnumdepth}{1}
\renewcommand{\thesection}{S\arabic{section}}
\renewcommand{\theHsection}{S\arabic{section}}

\begin{center}
{\large\bfseries Supplemental Material for\\[3pt]
``Multiparameter Heisenberg scaling with little but high-dimensional entanglement''}
\end{center}
\vspace{6pt}

\section{Preliminaries: QFIM, classical covariance matrices, and normalization of the encoding}
\label{sec:SmPrelim}

In this section, we collect the properties of the QFIM and of classical covariance matrices that we use throughout, and we derive two consequences of the normalization of the encoding.

\paragraph{Properties of the QFIM.}
We use the following properties of the QFIM for unitary encodings~\cite{ref:LiuQFIMReview,ref:PezzeAtomicReview,ref:TothPetzVariance,ref:YuConvexRoof}, with matrix inequalities understood in the positive semidefinite order.
\begin{enumerate}[label=(\alph*),leftmargin=*,itemsep=1pt,topsep=2pt]
\item For a pure state $\ket{\psi}$ and a unitary encoding with generators $\vec G=\{G_\mu\}$, the QFIM is $F_Q[\psi]=4\Cov_\psi(\vec G)$, as in \cref{eq:PureQFIM}, and in particular it can be written as $[\Cov_\psi(\vec G)]_{\mu \nu}=\operatorname{Re}\langle g_\mu | g_\nu  \rangle-\langle\psi|g_\mu \rangle\langle\psi|g_\nu\rangle$, where we defined the vectors $\ket{g_\mu}:=G_\mu|\psi\rangle$.
\item For a general density matrix, it is {\it convex} under mixing and upper bounded by the covariance of the generators, i.e., it satisfies 
\begin{equation}
\begin{aligned}
F_Q[\varrho]&\leq\sum_\ell p_\ell F_Q[\psi_\ell] \leq4\Cov_\varrho(\vec G) ,
\end{aligned}
\end{equation}
where $\{p_\ell , \ket{\psi_\ell} \}$ is any pure-state decomposition: $\varrho=\sum_\ell p_\ell|\psi_\ell\rangle\langle\psi_\ell|$.
Here, the second inequality follows from the concavity of the covariance matrix.
\item For every purification $|\Psi\rangle$ of a density matrix $\varrho$ we have
\begin{equation}
   F_Q[\varrho]\leq 4\Cov_\varrho(\vec G) = 4\Cov_\Psi(\vec G) = F_Q[\Psi],
\end{equation}
with the generators being $G_\mu\otimes\one$. This simply follows from the upper bound in (b).
\item For linear combinations $G'_\nu=\sum_\mu\Theta_{\nu\mu}G_\mu$ with any real matrix $\Theta$, the QFIM transforms as $F'_Q=\Theta F_Q\Theta^{\mathsf T}$. An invertible $\Theta$ that does not depend on $N$ preserves the number of eigenvalues that grow as $N^2$, since $\lambda_{\min}(\Theta^{\mathsf T}\Theta)\lambda_k(F_Q)\leq\lambda_k(F'_Q)\leq\lambda_{\max}(\Theta^{\mathsf T}\Theta)\lambda_k(F_Q)$.
\item The QFIM can be equivalently defined as the maximum of the CFIM over all measurements $\Pi=\{\Pi_y\}$, where the CFIM $[F_C[\varrho,\Pi]]_{\mu\nu}=\sum_y\partial_\mu p(y)\,\partial_\nu p(y)/p(y)$ is computed from the outcome probabilities $p(y)$. More precisely, for every direction $\bm u\in\mathbb R^p$,
\begin{equation}
\bm u^{\mathsf T}F_Q[\varrho]\bm u=\max_\Pi\bm u^{\mathsf T}F_C[\varrho,\Pi]\bm u,
\label{eq:SmQfimMax}
\end{equation}
which is the standard single-parameter result applied to the parameter $t$ in $\bm\theta=t\bm u$, whose QFI and CFI are $\bm u^{\mathsf T}F_Q[\varrho]\bm u$ and $\bm u^{\mathsf T}F_C[\varrho,\Pi]\bm u$, respectively. As a simple consequence, $F_C[\varrho,\Pi]\leq F_Q[\varrho]$ for every measurement. In contrast to the single-parameter case, the maximum in \cref{eq:SmQfimMax} may require different measurements for different $\bm u$.
\end{enumerate}

In the proofs below, we replace the generators by simpler operators that act on the probe in nearly the same way. From property~(a) we can bound the change in the QFIM elements caused by approximating the vectors $|g_\mu\rangle$.
If we consider a vector $\{\tilde G_\mu\}$ that approximates the action of $\{G_\mu\}$ on the probe, in the sense that $\bra{\psi} (\tilde G_\mu - G_\mu)^2 \ket{\psi} \leq \epsilon^2$ for all $\mu$, and assuming that $\| G_\mu \| \leq \Lambda$ and  $\| \tilde G_\mu \| \leq \Lambda$ (i.e., the operators have bounded norms), then it is easy to see that
\begin{equation}
   | [\Cov_\psi(\vec G)]_{\mu \nu} - [\Cov_\psi(\tilde{\vec G})]_{\mu \nu} | \leq 4 \Lambda \epsilon ,
\label{eq:SmCovEstimate}
\end{equation}
which simply follows from
the Cauchy--Schwarz inequality
\begin{equation}
\bigl|\langle\psi|(G_\mu-\tilde G_\mu)X|\psi\rangle\bigr|\leq\sqrt{\langle\psi|(G_\mu-\tilde G_\mu)^2|\psi\rangle\,\langle\psi|X^2|\psi\rangle}\leq\epsilon\Lambda\qquad\text{for }X=G_\nu,\ \tilde G_\nu,\ \Lambda\one.
\label{eq:SmCauchySchwarz}
\end{equation}
Indeed, the difference $[\Cov_\psi(\vec G)]_{\mu \nu}-[\Cov_\psi(\tilde{\vec G})]_{\mu \nu}$ consists of the four terms $\operatorname{Re}\langle\psi|(G_\mu-\tilde G_\mu)G_\nu|\psi\rangle$, $\operatorname{Re}\langle\psi|(G_\nu-\tilde G_\nu)\tilde G_\mu|\psi\rangle$, $-\langle\psi|(G_\mu-\tilde G_\mu)|\psi\rangle\langle\psi|G_\nu|\psi\rangle$, and $-\langle\psi|(G_\nu-\tilde G_\nu)|\psi\rangle\langle\psi|\tilde G_\mu|\psi\rangle$, each of which is at most $\epsilon\Lambda$ in modulus by \cref{eq:SmCauchySchwarz} and $|\langle\psi|G_\nu|\psi\rangle|,|\langle\psi|\tilde G_\mu|\psi\rangle|\leq\Lambda$.
We will use this estimate later in \cref{sec:SmBranches,sec:SmMainProof} for the proof of \cref{thm:Main}.

\paragraph{Classical covariance matrices.}
\Cref{eq:GHZQfim} and \cref{thm:Main} express the QFIM through the covariance matrix of a classical random vector. If the vector takes the values $\bm x_j\in\mathbb R^p$ with probabilities $w_j$ and has the mean $\bar{\bm x}=\sum_jw_j\bm x_j$, this covariance matrix is
\begin{equation}
\Cov_{\bm w}(\bm x)=\sum_jw_j(\bm x_j-\bar{\bm x})(\bm x_j-\bar{\bm x})^{\mathsf T}=\frac12\sum_{i,j}w_iw_j(\bm x_i-\bm x_j)(\bm x_i-\bm x_j)^{\mathsf T}.
\label{eq:SmClassicalCovDef}
\end{equation}
Since $\bm u^{\mathsf T}\Cov_{\bm w}(\bm x)\bm u=\sum_jw_j[(\bm x_j-\bar{\bm x})\cdot\bm u]^2$, the range of $\Cov_{\bm w}(\bm x)$ is spanned by the deviations $\bm x_j-\bar{\bm x}$ of the points with nonzero weights. For $r$ such points, the deviations obey $\sum_jw_j(\bm x_j-\bar{\bm x})=\bm0$, so that at most $r-1$ of them are linearly independent and the rank is at most $r-1$. The trace of the covariance matrix is $\Tr\Cov_{\bm w}(\bm x)=\frac12\sum_{i,j}w_iw_j\|\bm x_i-\bm x_j\|^2$.

\paragraph{Normalization of the encoding.}
The standard $N^2$ Heisenberg scale applies if the coupling of each particle stays bounded as $N$ grows, as ensured for every parameter by \cref{eq:LoadBound,eq:DirectionalLoadBound}.
Couplings that grow with $N$ raise the Heisenberg scale accordingly (e.g., \cite{ref:BoixoGeneralizedLimits,ref:PezzeAtomicReview}), which is discussed below.
As in the main text, the generator of each parameter $\theta_\mu$ with $\mu=1,\ldots,p$ is a sum of terms, $G_\mu=\sum_Xg_{\mu,X}$ [\cref{eq:Encoding}]. Each Hermitian term $g_{\mu,X}$ acts on an arbitrary nonempty group $X$ of particles. We assume that the total coupling of every particle $n$ is bounded as [\cref{eq:LoadBound}],
\begin{equation}
\sum_{X\ni n}\|g_{\mu,X}\|\leq J,
\label{eq:SmLoadBound}
\end{equation}
where the sum runs over all groups that contain $n$. Terms proportional to the identity contribute only a global phase and may be omitted. For pair interactions $\sum_{n<m}J_{nm}h_{\mu,nm}$ with $\|h_{\mu,nm}\|\leq1$, one may take $J=\max_n\sum_m|J_{nm}|$. This constant is bounded independently of $N$ for finite-range interactions, absolutely summable long-range interactions, and all-to-all interactions with $J_{nm}\propto1/N$. We emphasize here that bounds on the norms of the generators alone would not suffice. Such a bound would allow Heisenberg scaling without entanglement: the star interaction $\sigma^z_1\sum_{m>1}\sigma^z_m$, whose norm is $N-1$, acts on the product state $|+\rangle|0\rangle^{\otimes(N-1)}$ like $(N-1)\sigma^z_1$ and thus has the QFI $4(N-1)^2$, because particle $1$ couples to all others. For many parameters, normalizing each generator separately as in \cref{eq:SmLoadBound} is not enough either. For example, $N$ parameters that all couple to $\sum_n\sigma^x_n$ have a QFI of only $4N$ each in the product state $|0\rangle^{\otimes N}$, but their normalized sum $(\theta_1+\cdots+\theta_N)/\sqrt N$ is imprinted by $\sqrt N\sum_n\sigma^x_n$ and has the QFI $4N^2$. This combination violates \cref{eq:DirectionalLoadBound}, which is therefore needed if the number of parameters grows with $N$.

From this assumption we prove two bounds, which are used in the following sections. The first is $\|G_\mu\|\leq NJ$ for each generator. To prove it, we sum \cref{eq:SmLoadBound} over all $N$ particles. Since every term $g_{\mu,X}$ acts on at least one particle, it appears at least once in the resulting double sum, so that
\begin{equation}
\begin{aligned}
\|G_\mu\|&\leq\sum_X\|g_{\mu,X}\|\leq\sum_{n=1}^N\sum_{X\ni n}\|g_{\mu,X}\|\leq NJ.
\end{aligned}
\label{eq:SmDoubleCounting}
\end{equation}
The normalized generators $H_\mu=G_\mu/N$ thus satisfy $\|H_\mu\|\leq J$.

The second bound is $D\leq2\sqrt pJ$, where $D$ quantifies the spread of the eigenvalues of the normalized generators of all normalized combinations of the parameters. More precisely, to define the spread $D$, consider a unit vector $\bm u=(u_1,\ldots,u_p)^{\mathsf T}$ and the combination $\bm u\cdot\bm\theta=\sum_\mu u_\mu\theta_\mu$ of the parameters. As in the main text, this combination has the generator $G_{\bm u}=\sum_\mu u_\mu G_\mu$, which can then be normalized as $H_{\bm u}=G_{\bm u}/N=\sum_\mu u_\mu H_\mu$. The spread $D$ is the largest difference between two of its eigenvalues for any unit vector $\bm u$ and any $N$. To prove the bound, we use the triangle inequality and $\|H_\mu\|\leq J$, and obtain
\begin{equation}
\begin{aligned}
\|H_{\bm u}\|&\leq\sum_\mu|u_\mu|\,\|H_\mu\|\leq J\sum_\mu|u_\mu| \leq\sqrt pJ,
\end{aligned}
\label{eq:SmDirectionalNorm}
\end{equation}
where the last step uses the Cauchy--Schwarz inequality, $\sum_\mu|u_\mu|\leq\sqrt p\|\bm u\|=\sqrt p$. The eigenvalues of $H_{\bm u}$ therefore lie between $-\sqrt pJ$ and $\sqrt pJ$, so that $D\leq2\sqrt pJ$. Under \cref{eq:DirectionalLoadBound}, $G_{\bm u}$ itself obeys \cref{eq:SmLoadBound}, so that \cref{eq:SmDoubleCounting} gives $\|H_{\bm u}\|\leq J$ and thus $D\leq2J$ for any number of parameters.

\paragraph{Couplings that grow with $N$.}
If the coupling of each particle grows with $N$, our bounds hold at a correspondingly larger scale. Suppose more generally that
\begin{equation}
\sum_{X\ni n}\|g_{\mu,X}\|\leq J\frac{a_{\mu,N}}N
\label{eq:SmScaledLoadBound}
\end{equation}
for every particle $n$, with scales $a_{\mu,N}>0$ that may differ between the parameters. The rescaled generators $G'_\mu=(N/a_{\mu,N})G_\mu$ then obey \cref{eq:SmLoadBound} and describe the same encoding in the parameters $(a_{\mu,N}/N)\theta_\mu$, which leaves the probe and its entanglement unchanged. By property~(d), their QFIM has the elements $[F'_Q]_{\mu\nu}=N^2[F_Q]_{\mu\nu}/(a_{\mu,N}a_{\nu,N})$. \Cref{thm:Main,thm:Amount} and \cref{prop:Mixed} thus apply to $F'_Q$, where $D$ now denotes the largest difference between two eigenvalues of $\sum_\mu u_\mu G_\mu/a_{\mu,N}$ for any unit vector $\bm u$ and any $N$. If the number of parameters grows with $N$, the rescaled generators must also obey \cref{eq:DirectionalLoadBound}.

In particular, for a fixed number $p$ of parameters, a pure probe whose Schmidt rank is at most $R$ across every bipartition has
\begin{equation}
[F_Q[\psi_N]]_{\mu\nu}=4a_{\mu,N}a_{\nu,N}\bigl([\Cov_{\bm w}(\bm x)]_{\mu\nu}+o(1)\bigr)
\label{eq:SmScaledQfim}
\end{equation}
with at most $R$ points $\bm x_j$, so that at most $R-1$ eigenvalues of $F'_Q$ grow as $N^2$. For a common scale $a_{\mu,N}=a_N$, at most $R-1$ eigenvalues of $F_Q$ grow as $a_N^2$, which corresponds to errors that decrease as $1/a_N$. The CFIM of every measurement transforms in the same way, and our results on the attainability of the QFIM thus carry over.

For example, the collective generators $(\sum_n\sigma_n^\alpha)^q$ of fixed order $q$~\cite{ref:BoixoProductStates,ref:ImaiNonlinearMetrology}, with $\alpha=x,y,z$, expand into $N^q$ products of $q$ single-particle operators, at most $qN^{q-1}$ of which involve a given particle. They therefore obey \cref{eq:SmScaledLoadBound} with $a_N=N^q$, as do all-to-all $q$-body interactions with bounded terms~\cite{ref:BoixoGeneralizedLimits}, and generators of different orders $q_\mu$ can be combined with $a_{\mu,N}=N^{q_\mu}$. For the collective generators, the QFI can grow as $N^{2q}$~\cite{ref:BoixoGeneralizedLimits,ref:PezzeAtomicReview} and already grows as $N^{2q-1}$ for suitable product states~\cite{ref:BoixoProductStates,ref:BoixoDynamicsEntanglement}, i.e., faster than $N^2$ for $q\geq2$ without entanglement in the probe. Similarly, for the linear generator $N\sum_n\sigma_n^\alpha$, with $a_N=N^2$, the QFI of suitable product states grows as $N^3$, and no entanglement is generated during the encoding~\cite{ref:BoixoDynamicsEntanglement}. Both cases agree with \cref{eq:SmScaledQfim}, which implies that the QFI of every product state ($R=1$) vanishes relative to $a_N^2$. Conversely, the dimension bound remains tight at the scale $N^{2q}$. For the nonlinear population generators $G_\mu=(\sum_n|\mu\rangle_n\langle\mu|)^q$ with $\mu=1,\ldots,K$, the components of the GHZ-like states~\eqref{eq:GHZ} satisfy $G_\mu|\bar j\rangle=N^q\delta_{\mu j}|\bar j\rangle$, so that the QFIM of these states is given by \cref{eq:GHZQfim} with $N^2$ replaced by $N^{2q}$, and $K+1$ components again give $K$ directions.

Scales other than integer powers of $N$ arise for long-range interactions that are not summable. On a chain of $N\geq2$ particles, the pair interaction $\sum_{n<m}|n-m|^{-\gamma}\sigma_n^z\sigma_m^z$ obeys \cref{eq:SmScaledLoadBound} with $a_N=N^{2-\gamma}$ for $0\leq\gamma<1$ and $a_N=N\ln N$ for $\gamma=1$, which is also the order of its eigenvalue spread.

\section{Key examples with GHZ-like probes}
\label{sec:SmGHZ}

GHZ-like (or multimode NOON-like) states are natural candidates for optimal probes in the joint estimation of several phases with commuting generators~\cite{ref:HumphreysMultiplePhases,ref:HongMultimodeNOON,ref:FirstRoundManuscript}. In fact, for the paradigmatic example of one generator the usual GHZ state is optimal, as it is the equal superposition of the eigenstates with the largest and the smallest eigenvalue and thus maximizes the QFI~\cite{ref:BollingerGHZ,ref:GiovannettiQuantumMetrology,ref:PezzeSmerzi2009}.

\subsection{QFIM of GHZ-like probes}

Here, we derive \cref{eq:GHZQfim} for commuting generators and GHZ-like probes.
Consider an orthonormal single-particle basis $|0\rangle,\ldots,|r-1\rangle$, and let us denote the product of $N$ identical single-particle basis states as $|\bar j\rangle=|j\rangle^{\otimes N}$. 
A general GHZ-like state with $r$ components can be written as
\begin{equation}
\begin{aligned}
|\GHZ_{\bm w}\rangle&=\sum_{j=0}^{r-1}\sqrt{w_j}e^{\iu\varphi_j}|\bar j\rangle=\sum_{j=0}^{r-1}\sqrt{w_j}\,|j\rangle^{\otimes|A|}\otimes\bigl(e^{\iu\varphi_j}|j\rangle^{\otimes|A^c|}\bigr) ,
\end{aligned}
\label{eq:SmGeneralCat}
\end{equation}
where we allowed arbitrary positive weights $w_j>0$ with $\sum_jw_j=1$ and also arbitrary phases $\varphi_j$, and in the second equality
we partitioned the state in two parts $A|A^c$.
The factors on each side are orthonormal, so the last expression is a Schmidt decomposition with squared coefficients $\{w_j\}_{j=0}^{r-1}$. This, in particular, means that the Schmidt rank of $|\GHZ_{\bm w}\rangle$ across this bipartition is $r$ and the marginal entropy of each subsystem is given by
\begin{equation}
    S(\varrho_A) = -\sum_jw_j\log_2w_j = S(\varrho_{A^c}),
\end{equation}
where $\varrho_A= \sum_j w_j \ketbra{j}^{\otimes |A|}$ is the reduced density matrix of subsystem $A$ and similarly for its complement. 
Equal weights and zero phases give the usual GHZ state for $r=2$. When $j$ labels modes, the first expression defines a multimode NOON-like state with all $N$ particles in one mode in each component~\cite{ref:HumphreysMultiplePhases}.

Assume $G_\mu|\bar j\rangle=Nx_{\mu,j}|\bar j\rangle$, where the vectors $\bm x_j=(x_{1,j},\ldots,x_{p,j})^{\mathsf T}$ may depend on $N$. For identical single-particle generators, this condition holds when $g_\mu|j\rangle=x_{\mu,j}|j\rangle$, i.e., $\ket{j}$ are eigenstates of $g_\mu$ with eigenvalue $x_{\mu,j}$. For commuting generators $\{g_\mu\}$, one can find a common complete basis of such eigenvectors, which leads to:
\begin{equation}
\begin{aligned}
[F_Q[\GHZ_{\bm w}]]_{\mu\nu}&=2\langle G_\mu G_\nu+G_\nu G_\mu\rangle-4\langle G_\mu\rangle\langle G_\nu\rangle\\
&=4N^2\Bigl[\sum_jw_jx_{\mu,j}x_{\nu,j}-\sum_iw_ix_{\mu,i}\sum_jw_jx_{\nu,j}\Bigr]\\
&=4N^2[\Cov_{\bm w}(\bm x)]_{\mu\nu} ,
\end{aligned}
\label{eq:SmGeneralCatQfim}
\end{equation}
which follows essentially from property~(a) listed in \cref{sec:SmPrelim}.
The rank of $F_Q[\GHZ_{\bm w}]$ thus
equals $r-1$ when the differences $\bm x_1-\bm x_0,\ldots,\bm x_{r-1}-\bm x_0$ are linearly independent, and otherwise it is smaller. 
For $N$-independent points and weights, each nonzero eigenvalue is then proportional to $N^2$, which means that the rank of the QFIM, at most $r-1$, in this case is also the number of Heisenberg-scaling directions.

\subsection{Examples: single-particle and interacting population generators}

A first natural example is given by population generators $G_\mu=\sum_n|\mu\rangle_n\langle\mu|$ with $\mu=1,\ldots,K\leq d-1$, for which the GHZ-like states of \cref{eq:GHZ} represent an optimal class of probes, in the sense that $F_Q[\varrho]\leq F_Q[\GHZ_{\bm w}]$ holds for any state $\varrho$ of $N$ particles, with the mean populations $w_\mu=\Tr(\varrho G_\mu)/N$ and $w_0=1-\sum_\mu w_\mu$. Numerical evidence for the optimality of such probes in multiphase estimation, together with their optimal weights for the sum of the variances of all phases, was given in Ref.~\cite{ref:HumphreysMultiplePhases}; see also Ref.~\cite{ref:GoldbergMultiphase} for the optimal weights in related multiphase problems. By \cref{eq:SmGeneralCatQfim}, with the points $\bm x_0=\bm0$ and $\bm x_\mu=\bm e_\mu$, the unit vectors of $\mathbb R^K$, whose mean is $\bar{\bm x}=(w_1,\ldots,w_K)^{\mathsf T}$, the QFIM of these probes is
\begin{equation}
F_Q[\GHZ_{\bm w}]=4N^2\bigl[\operatorname{diag}(w_1,\ldots,w_K)-\bar{\bm x}\bar{\bm x}^{\mathsf T}\bigr],
\label{eq:SmPopulationQfim}
\end{equation}
which remains valid if some weights vanish.
The matrix inequality $F_Q[\varrho]\leq F_Q[\GHZ_{\bm w}]$ can be proved by simply comparing the variances of $G_{\bm u}$ for every real direction $\bm u$ as follows:
\begin{equation}
\begin{aligned}
\bm u^{\mathsf T}F_Q[\varrho]\bm u&\leq4\Var_\varrho(G_{\bm u})
\leq4N^2\Bigl[\sum_\mu w_\mu u_\mu^2-\Bigl(\sum_\mu w_\mu u_\mu\Bigr)^2\Bigr]\\
&=\bm u^{\mathsf T}F_Q[\GHZ_{\bm w}]\bm u ,
\end{aligned}
\label{eq:SmOptimality}
\end{equation}
where the first inequality follows from property~(c) in \cref{sec:SmPrelim}, and the second inequality follows from $G_{\bm u}^2\leq N\sum_\mu u_\mu^2G_\mu$, which is a consequence of the Cauchy--Schwarz inequality. Indeed, the population generators are diagonal in the product basis of single-particle levels, in which $G_\mu$ takes the value $n_\mu$, the number of particles in level $\mu$, with $\sum_\mu n_\mu\leq N$. On each of these basis states, $G_{\bm u}^2$ thus takes the value
\begin{equation}
\Bigl(\sum_\mu u_\mu n_\mu\Bigr)^2\leq\Bigl(\sum_\mu n_\mu\Bigr)\Bigl(\sum_\mu u_\mu^2n_\mu\Bigr)\leq N\sum_\mu u_\mu^2n_\mu,
\end{equation}
so that $\langle G_{\bm u}^2\rangle_\varrho\leq N\sum_\mu u_\mu^2\langle G_\mu\rangle_\varrho=N^2\sum_\mu w_\mu u_\mu^2$, while $\langle G_{\bm u}\rangle_\varrho=N\sum_\mu w_\mu u_\mu$.
This inequality holds for every $\bm u$, thus proving the matrix inequality.

We have thus proven that the optimal probes are such GHZ-like states, and only their weights remain to be chosen. If all $K$ phases are treated with equal importance, the optimal weights can be chosen in the form $w_0=1-\delta$ and $w_\mu=\delta/K$ for $\mu=1,\ldots,K$. Indeed, by \cref{eq:SmPopulationQfim}, $F_Q[\GHZ_{\bm w}]$ is concave in the weights $w_1,\ldots,w_K$ in the positive semidefinite order, since $-\bar{\bm x}\bar{\bm x}^{\mathsf T}$ is, so that averaging optimal weights over all permutations of the $K$ phases, which makes them equal, does not decrease any concave function of the QFIM that treats all phases with equal importance and increases with the QFIM, such as the smallest eigenvalue of $F_Q$ or $-\Tr F_Q^{-1}$. Substituting $w_0=1-\delta$ and $w_\mu=\delta/K$, as in the main text,
we obtain
\begin{equation}
\begin{aligned}
\frac{F_Q[\GHZ_{\delta, K}]}{N^2}&=\frac{4\delta}K\Bigl(\one_K-\delta\,\frac{\bm1\bm1^{\mathsf T}}K\Bigr),
\end{aligned}
\label{eq:SmSkewedCatQfim}
\end{equation}
where we denoted this special case of GHZ-like state as $\ket{\GHZ_{\delta, K}}$ and $\bm1=(1,\ldots,1)^{\mathsf T}$.
The best value of $\delta$ depends on how the different directions are weighted. By \cref{eq:SmSkewedCatQfim}, the eigenvalues of the (Heisenberg-scaling-)normalized QFIM are $4\delta/K$ ($K-1$ times) and $4\delta(1-\delta)/K$, so that the smallest eigenvalue is largest for $\delta=1/2$. The bound $\Tr F_Q^{-1}/M$ on the sum of the variances of all phases, with $\Tr F_Q^{-1}=K[K-1+1/(1-\delta)]/(4\delta N^2)$, is instead smallest for $\delta=\sqrt K/(1+\sqrt K)$~\cite{ref:HumphreysMultiplePhases}.
For fixed $K$, the eigenvalues, as well as the entanglement entropy $h(\delta)+\delta\log_2K$ across every bipartition, vanish as $\delta\to0$. Requiring $\lambda_K(F_Q)/N^2\geq c$ then imposes $4\delta(1-\delta)/K\geq c$, so both $\delta$ and the entanglement entropy remain bounded away from zero.

The same GHZ-like probes can be used with interactions involving several particles. For fixed $q$ and $N\geq q$, take $G_\mu^{[q]}=q^{-1}\sum_{n=1}^{N-q+1}\bigotimes_{i=0}^{q-1}|\mu\rangle_{n+i}\langle\mu|$, where each projector acts on $q$ consecutive particles and as the identity on the others. Each particle occurs in at most $q$ terms of norm $1/q$, so \cref{eq:LoadBound} holds with $J=1$. On component $|\bar j\rangle$, every projector has eigenvalue $\delta_{\mu j}$, and hence $G_\mu^{[q]}|\bar j\rangle=[(N-q+1)/q]\delta_{\mu j}|\bar j\rangle$. The GHZ-like probe with $w_0=1-\delta$ and $w_\mu=\delta/K$ therefore has QFIM given by
\begin{equation}
\begin{aligned}
F_Q[\GHZ_{\delta, K}]&=\frac{4(N-q+1)^2}{q^2}\bigl[\operatorname{diag}(w_1,\ldots,w_K)-\bar{\bm x}\bar{\bm x}^{\mathsf T}\bigr]=\frac{4\delta(N-q+1)^2}{Kq^2}\Bigl(\one_K-\delta\,\frac{\bm1\bm1^{\mathsf T}}K\Bigr).
\end{aligned}
\label{eq:SmFixedQQfim}
\end{equation}
For fixed $q$, $K$, and $0<\delta<1$, all $K$ eigenvalues still scale as $N^2$, so the dimension bound remains tight. The $N^2$ prefactors of these eigenvalues are smaller than those for the population generators by the factor $1/q^2$.

\subsection{Single-particle readout attaining the QFIM}

Projective measurements that attain the QFIM of pure states have been characterized in Refs.~\cite{ref:MatsumotoPureState,ref:PezzeOptimalMeasurements}, and explicit constructions for multimode NOON-like states were given in Refs.~\cite{ref:HumphreysMultiplePhases,ref:GoldbergMultiphase}. For GHZ-like probes, such a measurement can be performed on a single particle after undoing the preparation, as proposed for GHZ states of qubits in Ref.~\cite{ref:HuelgaFrequencyStandards}. Indeed, for the encoding $U_{\bm\theta}=\exp[-\iu\sum_\mu\theta_\mu G_\mu]$ and $\varphi_j=0$, the parameter-independent unitary $U_{\mathrm{dec}}|\bar j\rangle=|j\rangle_1\otimes|0\rangle^{\otimes(N-1)}$ (cf.~\cref{fig:scheme}), implemented by the inverse controlled shifts $|j\rangle_1|k\rangle_n\mapsto|j\rangle_1|k-j\bmod d\rangle_n$ for $n=2,\ldots,N$, maps the encoded probe onto $|\xi_{\bm\theta}\rangle\otimes|0\rangle^{\otimes(N-1)}$, where $|\xi_{\bm\theta}\rangle=\sum_j\sqrt{w_j}e^{-\iu N\bm\theta\cdot\bm x_j}|j\rangle$, so that all parameter dependence is in the first particle. We complete $|e_0\rangle=|\xi_{\bm0}\rangle$ to a real orthonormal basis $|e_0\rangle,\ldots,|e_{r-1}\rangle$ of the span of $|0\rangle,\ldots,|r-1\rangle$, choose a real orthogonal $r\times r$ matrix $O$ with $O_{y0}=1/\sqrt r$, and measure the first particle in the orthonormal basis
\begin{equation}
|m_y\rangle=\frac{|e_0\rangle}{\sqrt r}+\iu\sum_{a=1}^{r-1}O_{ya}|e_a\rangle,\qquad y=0,\ldots,r-1.
\label{eq:SmReadoutBasis}
\end{equation}
At the operating point, the outcome probabilities are $p(y)=1/r$, and their derivatives are $\partial_\mu p(y)=-(2N/\sqrt r)\sum_{a\geq1}O_{ya}\langle e_a|v_\mu\rangle$. Here, the real vectors $|v_\mu\rangle=\sum_j\sqrt{w_j}(x_{\mu,j}-\bar x_\mu)|j\rangle$, with $\bar x_\mu=\sum_jw_jx_{\mu,j}$, are orthogonal to $|\xi_{\bm0}\rangle$ and have the inner products $\langle v_\mu|v_\nu\rangle=[\Cov_{\bm w}(\bm x)]_{\mu\nu}$. The orthogonality of $O$ then gives the CFIM of this measurement $\Pi_{\mathrm m}$,
\begin{equation}
[F_C[\GHZ_{\bm w},\Pi_{\mathrm m}]]_{\mu\nu}=\sum_y\frac{\partial_\mu p(y)\,\partial_\nu p(y)}{p(y)}=4N^2\langle v_\mu|v_\nu\rangle=[F_Q[\GHZ_{\bm w}]]_{\mu\nu},
\label{eq:SmReadoutCfim}
\end{equation}
so that the measurement attains the QFIM for every $N$. Concretely, this can be implemented by a single-particle unitary $V_{\mathrm m}|m_y\rangle=|y\rangle$ followed by level detection.

\section{Proof of Lemma~1: construction of approximate generators and conditional states}
\label{sec:SmBranches}

Here, we provide the details of the proof of \cref{lem:TwoSided}.
For each normalized generator $H_\mu=N^{-1}\sum_Xg_{\mu,X}$, and a given probe state $\varrho$, we pick a small number of its terms,
and a weighted average of the selected terms gives the operator $B_\mu$. We then let $T$ be the group of all particles on which the selected terms act and obtain $A_\mu$ by removing from $H_\mu$ all terms that act on a particle of $T$.

Concretely, the proof of Lemma~1 consists of three steps. First, we approximate a single generator $H_\mu$ by an operator $B_\mu$ that acts on a small set $T_\mu$ of particles. Second, for several generators $H_\mu$, we guarantee that the resulting operators $B_\mu$ commute with one another, by ensuring that the various sets $T_\mu$ do not intersect. Third, we construct the operators $A_\mu$ on the remaining large subsystem $S$, the complement of $T=\bigcup_\mu T_\mu$, and show that the QFIM has the correct Heisenberg scaling. Overall, the proof selects the terms step by step, where in each step the selected candidate does at least as well as a candidate picked at random with suitable probabilities, a derandomization technique known as the method of conditional probabilities~\cite[Ch.~16]{ref:AlonSpencer}.

\subsection{Construction of one approximate generator}

Consider the normalized generators
\begin{equation}
H_\mu=\frac{G_\mu}{N}=\frac1N\sum_Xg_{\mu,X},
\end{equation}
which obey the constraint $\sum_{X\ni n}\|g_{\mu,X}\|\leq J$ on the local coupling strength for every particle $n$ and every $\mu$. Our goal is to find a bipartition $S|T$ of the particles in which $T$ contains only a few particles, so that $\frac{|T|}{N}\rightarrow0$, and to construct the operators $A_\mu$ and $B_\mu$.
The first step of the proof concerns a single generator, so we drop the parameter index $\mu$.
We aim to construct an arithmetic mean
\begin{equation}\label{eq:BarithmeanfX}
B=\frac1m\sum_{a=1}^mf_{X_a},
\end{equation}
such that the approximation error satisfies $\Tr[\varrho(B-H)^2]\rightarrow0$ and the number of particles involved satisfies $\left|\bigcup_{a=1}^mX_a\right|=o(N)$. Here, $m$ is an integer that we are free to choose, and the $f_{X_a}$ are operators obtained by reweighting the original terms $g_X$.
The question now is how to choose $X_1,\ldots,X_m$. If we simply selected a few of the terms $g_X$ and averaged them, the result would generally not be close to $H$. One can show that probabilistically it is possible to find such a weighting and pick terms at random so that with a nonzero probability one achieves the aforementioned goal of low approximation error and $o(N)$ total particles. Here, we instead show that such a construction does indeed exist by making it fully deterministic. First, we write
a convex decomposition of the normalized generator:
\begin{equation}\label{eq:convDecHfX}
H=\sum_X\omega_Xf_X,
\end{equation}
with $\omega_X\geq0$ and $\sum_X\omega_X=1$, such that
the norm of each candidate operator obeys the uniform bound $\|f_X\|\leq J$.
Once $H$ is written in this way as a weighted average of many bounded operators, we can hope to approximate it by the average of only a few of them.

The original constraint reads $\sum_{X\ni n}\|g_X\|\leq J$, and summing it over all particles implies
\begin{equation}
\sum_X|X|\left\|g_X\right\|\leq NJ,
\label{eq:SmGreedyCounting}
\end{equation}
since each term $g_X$ is counted once for each of its $|X|$ particles, which controls the total strength of $H$ (cf.~\cref{eq:SmDoubleCounting}).

We now define the weights $\omega_X=\frac{\|g_X\|}{NJ}$, and correspondingly the new candidate operators
\begin{equation}
f_X=\frac{g_X}{N\omega_X}=\frac{Jg_X}{\|g_X\|},
\end{equation}
which are bounded as $\|f_X\|=J$ and provide the convex decomposition we were looking for in \cref{eq:convDecHfX} (including also the empty set as a candidate to complete the convex combination). Indeed, since $|X|\geq1$, \cref{eq:SmGreedyCounting} gives $\sum_X\omega_X\leq1$, and we assign the remaining weight to the empty set, with $\omega_\emptyset=1-\sum_{X\neq\emptyset}\omega_X$ and $f_\emptyset=0$, which involves no particles.
Furthermore, these operators involve at most one particle on weighted average:
\begin{equation}
\begin{aligned}
\sum_X\omega_X|X|&= \frac1{NJ}\sum_X|X|\left\|g_X\right\| \leq 1 ,
\end{aligned}
\label{eq:SmGreedySize}
\end{equation}
which follows from \cref{eq:SmGreedyCounting}.

Next, we deterministically select $m$ of these operators such that their arithmetic mean in \cref{eq:BarithmeanfX}
approximates the action of $H$ on the given state without involving too many particles. With the accumulated error $\Gamma_a=\sum_{b=1}^a(f_{X_b}-H)$, for which $\Gamma_0=0$ and $\Gamma_m=m(B-H)$, we select in the $a$th step the candidate $X_a$ that minimizes the cost function
\begin{equation}
C_a(X)=\frac1{J^2}\Tr\bigl[\varrho(\Gamma_{a-1}+f_X-H)^2\bigr]+|X|,
\label{eq:SmCostFunction}
\end{equation}
whose first term is the squared error after the selection of $X$, in units of $J^2$, and whose second term is the number of particles of $X$. Since $\sum_X\omega_X(f_X-H)=0$ by \cref{eq:convDecHfX}, the terms linear in $f_X-H$ vanish on weighted average, and
\begin{equation}
\sum_X\omega_XC_a(X)=\frac{\Tr(\varrho\Gamma_{a-1}^2)}{J^2}+\frac1{J^2}\Tr\Bigl[\varrho\Bigl(\sum_X\omega_Xf_X^2-H^2\Bigr)\Bigr]+\sum_X\omega_X|X|\leq\frac{\Tr(\varrho\Gamma_{a-1}^2)}{J^2}+2,
\end{equation}
where we used $f_X^2\leq J^2\one$, $H^2\geq0$, and \cref{eq:SmGreedySize}. Since the minimum of $C_a(X)$ is at most its weighted average, the selected candidate obeys $\Tr(\varrho\Gamma_a^2)/J^2+|X_a|\leq\Tr(\varrho\Gamma_{a-1}^2)/J^2+2$. Iterating this inequality from $a=1$ to $m$ and using $\Gamma_m=m(B-H)$ gives
\begin{equation}
\frac{m^2}{J^2}\Tr[\varrho(B-H)^2]+\sum_{a=1}^m|X_a|\leq2m.
\label{eq:SmGreedySelection}
\end{equation}
This completes the first step of the proof, the deterministic selection for a single parameter, as we have simultaneously obtained a bound on the approximation error, $\Tr[\varrho(B-H)^2]\leq\frac{2J^2}{m}$, and a bound on the number of particles, $\sum_{a=1}^m|X_a|\leq2m$.

\subsection{Extension to several commuting generators}

The second step extends the construction from a single parameter to several parameters and makes all $B_\mu$ commute. We restore the parameter index and consider $H_1,H_2,\ldots,H_p$. If the single-parameter method above were applied directly to each $H_\mu$, the resulting $B_1,B_2,\ldots,B_p$ might act on the same particles and hence need not commute. For this reason, once an operator $B_\mu$ has been constructed, we must exclude the particles it uses from the selections for all subsequent parameters. We denote the set of particles involved for the $\mu$th parameter by $T_\mu=\bigcup_{a=1}^mX_a$. We begin with $H_1$ and apply the deterministic selection above directly, which gives $|T_1|\leq2m$ and $\|(B_1-H_1)|\psi\rangle\|:= \sqrt{\bra{\psi} (B_1-H_1)^2\ket{\psi}} \leq J\sqrt{\frac2m}$. Turning to the second parameter, we first remove all interaction terms that involve particles of $T_1$ and define
\begin{equation}
H_2'=\frac1N\sum_{X:X\cap T_1=\emptyset}g_{2,X}.
\end{equation}
Since $H_2'$ is obtained from $H_2$ merely by omitting some interaction terms, the remaining terms clearly still satisfy the original coupling constraint [\cref{eq:LoadBound}]. Applying the single-parameter deterministic selection to $H_2'$ then yields an operator $B_2$ that satisfies $\|(B_2-H_2')|\psi\rangle\|\leq J\sqrt{\frac2m}$ and necessarily involves no particle of $T_1$. Therefore,
\begin{equation}
[B_1,B_2]=0.
\end{equation}
It remains to show that $H_2'$ and $H_2$ differ only slightly. Since $H_2-H_2'=\frac1N\sum_{X:X\cap T_1\neq\emptyset}g_{2,X}$, the triangle inequality gives
\begin{equation}
\begin{aligned}
\|H_2-H_2'\|&\leq \frac1N\sum_{X:X\cap T_1\neq\emptyset}\|g_{2,X}\| \leq \frac1N\sum_{n\in T_1}\sum_{X\ni n}\|g_{2,X}\|.
\end{aligned}
\label{eq:SmGreedyRemovedTerms}
\end{equation}
The second inequality holds because every removed interaction term acts on at least one particle of $T_1$ and is thus counted at least once on the right-hand side. Using the constraint $\sum_{X\ni n}\|g_{2,X}\|\leq J$, we then obtain $\|H_2-H_2'\|\leq\frac{J|T_1|}{N} \leq \frac{2Jm}{N}$, as we have $|T_1|\leq2m$. Finally, by the triangle inequality,
\begin{equation}
\begin{aligned}
\|(B_2-H_2)|\psi\rangle\|&\leq \|(B_2-H_2')|\psi\rangle\|+\|(H_2'-H_2)|\psi\rangle\|\leq J\sqrt{\frac2m}+\frac{2Jm}{N}.
\end{aligned}
\label{eq:SmGreedyTwoParameters}
\end{equation}
Exact commutation of $B_1$ and $B_2$ thus comes at the price of an additional error of $O(m/N)$.

Suppose now that the operators for the first $\mu-1$ parameters have all been constructed. We define the set of particles used so far as
\begin{equation}
U=\bigcup_{\nu=1}^{\mu-1}T_\nu.
\end{equation}
Since each parameter uses at most $2m$ particles [\cref{eq:SmGreedySelection}], we have $|U|\leq2(\mu-1)m$. Removing all interaction terms that involve particles of $U$ gives
\begin{equation}
H_\mu'=\frac1N\sum_{X:X\cap U=\emptyset}g_{\mu,X}.
\end{equation}
The same derivation as above [\cref{eq:SmGreedyRemovedTerms}] then yields
\begin{equation}
\|H_\mu-H_\mu'\|\leq\frac{J|U|}{N}\leq\frac{2(\mu-1)Jm}{N}.
\end{equation}
Applying the deterministic selection to $H_\mu'$ gives $\|(B_\mu-H_\mu')|\psi\rangle\|\leq J\sqrt{\frac2m}$, so that the error of this construction obeys the bound [\cref{eq:SmGreedyTwoParameters}]
\begin{equation}
\|(B_\mu-H_\mu)|\psi\rangle\|\leq J\sqrt{\frac2m}+\frac{2(p-1)Jm}{N}.
\label{eq:SmGreedyError}
\end{equation}
The first term comes from the finite number of deterministic selections, and the second from excluding the particles already occupied by the preceding parameters. For a general mixed state, it suffices to replace the norm here by $\|(B_\mu-H_\mu)\sqrt{\varrho}\|_2:=\sqrt{\Tr[\varrho (B_\mu - H_\mu)^2]}$. For fixed $p$, both error terms vanish as long as $m$ is chosen such that $m\rightarrow\infty$ and $\frac mN\rightarrow0$; for example, one may choose $m=\lfloor\sqrt N/p\rfloor$. This completes the second step of the proof.

\subsection{Constructing the complement generators $A_\mu$}

In the third step, we construct the operators $A_\mu$ on the large subsystem $S$. The small subsystem $T=\bigcup_{\mu=1}^pT_\mu$ obtained above satisfies $|T|\leq2pm$. We define the large subsystem as the set of remaining particles,
\begin{equation}
S=\{1,\ldots,N\}\backslash T.
\end{equation}
To construct $A_\mu$ on $S$, we simply remove from the original generator $H_\mu$ all interaction terms that involve particles of $T$,
\begin{equation}
A_\mu=\frac1N\sum_{X\subseteq S}g_{\mu,X}.
\end{equation}
Since $A_\mu$ is the sum of a subset of the interaction terms of $H_\mu$, we have $\|A_\mu\|\leq J$ [\cref{eq:SmGreedyCounting}]. Its deviation from $H_\mu$ in operator norm satisfies [\cref{eq:SmGreedyRemovedTerms}]
\begin{equation}
\begin{aligned}
\|H_\mu-A_\mu\|&\leq \frac1N\sum_{X:X\cap T\neq\emptyset}\|g_{\mu,X}\|\\
&\leq \frac1N\sum_{n\in T}\sum_{X\ni n}\|g_{\mu,X}\|\\
&\leq \frac{J|T|}{N}\\
&\leq \frac{2pJm}{N}.
\end{aligned}
\label{eq:SmGreedyRetained}
\end{equation}
We thus obtain an approximation in operator norm.
For fixed $p$, letting $m\rightarrow\infty$ and $\frac mN\rightarrow0$ as $N\to\infty$, for example with $m=\left\lfloor\frac{\sqrt N}{p}\right\rfloor$, we obtain [\cref{eq:SmGreedyRetained,eq:SmGreedyError}]
\begin{equation}
\begin{aligned}
\|(A_\mu-B_\mu)|\psi\rangle\|&\leq \|(A_\mu-H_\mu)|\psi\rangle\|+\|(H_\mu-B_\mu)|\psi\rangle\| \rightarrow 0.
\end{aligned}
\end{equation}
Combining the three steps, we arrive at a construction for which
\begin{equation}
A_\mu|\psi\rangle\approx H_\mu|\psi\rangle\approx B_\mu|\psi\rangle,
\end{equation}
where all $B_\mu$ commute with one another.

In summary, we have proved the following statement. Let $m$ be a positive integer with $pm\leq\sqrt N$. Then there exist a group $T$ of at most $2pm$ particles, Hermitian operators $A_\mu$ on the other particles $S$, and commuting Hermitian operators $B_\mu$ on $T$. All these operators have norm at most $J$ and satisfy
\begin{equation}
\begin{aligned}
\|H_\mu-A_\mu\|&\leq\frac{2pJm}N,\\
\|(B_\mu-H_\mu)\sqrt\varrho\|_2&\leq J\sqrt{\frac2m}+\frac{2(p-1)Jm}N.
\end{aligned}
\label{eq:SmTwoSided}
\end{equation}
The first bound holds in operator norm and thus for every state, whereas the second bound refers to the given state $\varrho$.

\Cref{lem:TwoSided} follows if we let $m$ grow with $N$, as we do in all applications below. In this case $T$ contains a vanishing fraction of the particles, and both bounds in \cref{eq:SmTwoSided} vanish for large $N$ uniformly in the state. We denote such terms by $o(1)$. The two bounds also control the difference between $A_\mu$ and $B_\mu$ in the state $\varrho$:
\begin{equation}
\begin{aligned}
\sum_{\mu=1}^p\Tr\bigl[\varrho(A_\mu-B_\mu)^2\bigr]&\leq2\sum_{\mu=1}^p\Tr\bigl[\varrho(A_\mu-H_\mu)^2\bigr]+2\sum_{\mu=1}^p\Tr\bigl[\varrho(H_\mu-B_\mu)^2\bigr]\\
&\leq2p\Bigl(\frac{2pJm}N\Bigr)^2+2p\Bigl(J\sqrt{\frac2m}+\frac{2(p-1)Jm}N\Bigr)^2=o(1),
\end{aligned}
\label{eq:SmTwoSidedError}
\end{equation}
where the first line follows from the triangle inequality for $(\Tr[\varrho Y^2])^{1/2}=\|Y\sqrt\varrho\|_2$ and from $(a+b)^2\leq2a^2+2b^2$, and the second line uses both bounds in \cref{eq:SmTwoSided}.

\subsection{Scaling of the QFIM for the corresponding GHZ-like probes}

Having constructed the operators $B_\mu$ and $A_\mu$, we can now discuss the structure of a pure probe at the Heisenberg scale. This also follows the GHZ-like state construction of the commuting generator case in \cref{sec:SmGHZ}: the probe splits into components, as in \cref{eq:SmGeneralCat}, and its QFIM approaches a classical covariance matrix, as in \cref{eq:SmGeneralCatQfim}. Concretely, let $\{|j\rangle_T\}$ be a common eigenbasis of the commuting $B_\mu$ with $B_\mu|j\rangle_T=b_{\mu,j}|j\rangle_T$. As in \cref{eq:Branches}, we write $|\psi\rangle=\sum_j\sqrt{\pi_j}\,|\phi_j\rangle_S|j\rangle_T$ with weights $\pi_j>0$ and normalized conditional states $|\phi_j\rangle$ on $S$. The conditional states on $S$ need not be orthogonal, whereas the components $|\phi_j\rangle_S|j\rangle_T$ are orthogonal because their factors on $T$ are.
At order $N^2$, the QFIM is the covariance matrix of the values $\bm b_j=(b_{1,j},\ldots,b_{p,j})^{\mathsf T}$ with the probabilities $\pi_j$. Indeed, the $B_\mu$ are diagonal in the basis $\{|j\rangle_T\}$, so that their covariance matrix $\Cov_\psi(\vec B)$ in $|\psi\rangle$ is the covariance matrix $\Cov_{\bm\pi}(\bm b)$ of these values. With the covariance matrix $\Cov_\psi(\vec H)$ of the normalized generators, \cref{eq:SmCovEstimate,eq:SmTwoSided} thus give
\begin{equation}
\begin{aligned}
\frac{F_Q[\psi]}{4N^2}&=\Cov_\psi(\vec H)=\Cov_\psi(\vec B)+o(1)=\Cov_{\bm\pi}(\bm b)+o(1).
\end{aligned}
\label{eq:SmBranchCovariance}
\end{equation}
At the same time, the conditional states are approximate joint eigenstates of the $A_\mu$ with the eigenvalues $b_{\mu,j}$. To see this, we use that $B_\mu$ acts on $|j\rangle_T$ with the eigenvalue $b_{\mu,j}$ and that the $|j\rangle_T$ are orthonormal, which gives
\begin{equation}
\begin{aligned}
\epsilon_\mu^2&=\|(A_\mu-B_\mu)\ket{\psi}\|^2\\
&=\sum_j\pi_j\|(A_\mu-b_{\mu,j})\ket{\phi_j}\|^2\\
&=\sum_j\pi_j\Bigl[\Var_{\phi_j}(A_\mu)+\bigl(\langle A_\mu\rangle_{\phi_j}-b_{\mu,j}\bigr)^2\Bigr], 
\end{aligned}
\label{eq:SmConditionalError}
\end{equation}
and from \cref{eq:SmTwoSidedError} we have $\sum_\mu\epsilon_\mu^2=o(1)$.
Moreover, the conditional states of components with different values become orthogonal on $S$. Due to
the Hermiticity of $A_\mu$ we have
\begin{equation}
\begin{aligned}
|b_{\mu,i}-b_{\mu,j}|\,|\langle\phi_i|\phi_j\rangle|&=\bigl|\langle\phi_i|(A_\mu-b_{\mu,j})\ket{\phi_j}-\bra{\phi_i}(A_\mu-b_{\mu,i})\ket{\phi_j}\bigr|\\
&\leq\|(A_\mu-b_{\mu,j})\ket{\phi_j}\|+\|(A_\mu-b_{\mu,i})\ket{\phi_i}\| \rightarrow 0 ,
\end{aligned}
\label{eq:SmBranchOrthogonality}
\end{equation}
since, by \cref{eq:SmConditionalError}, both norms on the right-hand side tend to zero, except in components of vanishing total probability. Hence $|\langle\phi_i|\phi_j\rangle|\to0$ whenever $|b_{\mu,i}-b_{\mu,j}|\geq\eta$ for some $\mu$ and fixed $\eta>0$. In the remaining components, $\langle G_\mu\rangle/N$ approaches the corresponding value $b_{\mu,j}$, so values that differ by a fixed amount give expectation values of $G_\mu$ that differ by an amount of order $N$. Components with such values are macroscopically distinct, with conditional states that become orthogonal on $S$ and basis states that are already orthogonal on $T$~\cite{ref:RiedelRedundantRecords}.

\section{Proof of Theorem~1}
\label{sec:SmMainProof}
\label{sec:SmMeasurement}

We now prove \cref{thm:Main} by showing that, at the Heisenberg scale, every pure probe whose Schmidt rank is at most $R$ across every bipartition is a GHZ-like state with at most $R$ components. Following a similar reasoning as for the readout of GHZ-like probes in \cref{sec:SmGHZ}, we then show that a single measurement attains the QFIM of every pure probe at this scale.

\subsection{GHZ-like structure at the Heisenberg scale}

Let us consider a fixed number of parameters $p$ and consider a pure probe $|\psi\rangle$ whose Schmidt rank is at most $R$ across every bipartition. We use the bipartition $S|T$ and the operators $A_\mu$ and $B_\mu$ of \cref{sec:SmBranches}, with $m=\lfloor\sqrt N/p\rfloor$, together with the expansion $|\psi\rangle=\sum_j\sqrt{\pi_j}\,|\phi_j\rangle_S|j\rangle_T$ of the probe in the common eigenbasis of the $B_\mu$. We denote by $\epsilon_\mu'=\|(H_\mu-B_\mu)\ket{\psi}\|$ and $\epsilon_\mu=\|(A_\mu-B_\mu)\ket{\psi}\|$ the errors bounded in \cref{eq:SmTwoSided,eq:SmTwoSidedError}, and by $\epsilon^2=\sum_\mu\epsilon_\mu^2$ the total squared error. By these equations, $\epsilon_\mu'\leq\bar\epsilon'$ and $\epsilon\leq\bar\epsilon$, where $\bar\epsilon'$ and $\bar\epsilon^2$ denote the right-hand sides of the second line of \cref{eq:SmTwoSided} and of \cref{eq:SmTwoSidedError}, respectively. These bounds depend only on $N$, $p$, and $J$ and vanish for large $N$.

For each component $j$, let $\delta_j^2=\sum_\mu\|(A_\mu-b_{\mu,j})\ket{\phi_j}\|^2$, so that $\sum_j\pi_j\delta_j^2=\sum_\mu \epsilon^2_\mu=\epsilon^2$ by \cref{eq:SmConditionalError}. For two components $i$ and $j$, we apply the argument of \cref{eq:SmBranchOrthogonality} to the operator $A_{\bm u}=\sum_\mu u_\mu A_\mu$, where $\bm u$ is the unit vector along $\bm b_i-\bm b_j$. Since $\|(A_{\bm u}-\bm u\cdot\bm b_j)\ket{\phi_j}\|\leq\delta_j$ by the Cauchy--Schwarz inequality, we obtain
\begin{equation}
\|\bm b_i-\bm b_j\|\,|\langle\phi_i|\phi_j\rangle|\leq\delta_i+\delta_j.
\label{eq:SmValueOrthogonality}
\end{equation}

All conditional states lie in the support of the reduced state $\tau=\sum_j\pi_j|\phi_j\rangle\langle\phi_j|$ of the probe on $S$, whose dimension, the Schmidt rank across $S|T$, is at most $R$. We call a component good if $\delta_j\leq\delta^*$, with thresholds $\delta^*$ and $\zeta>2R\delta^*$ chosen below. From $\sum_j\pi_j\delta_j^2=\epsilon^2$ and \cref{eq:SmValueOrthogonality}, we obtain
\begin{equation}
\sum_{j\text{ not good}}\pi_j\leq\frac{\epsilon^2}{\delta^{*2}},\qquad|\langle\phi_i|\phi_j\rangle|\leq\frac{2\delta^*}{\zeta}<\frac1R\quad\text{for good $i$, $j$ with }\|\bm b_i-\bm b_j\|>\zeta.
\label{eq:SmGoodComponents}
\end{equation}
Hence, at most $R$ good components have values with pairwise distances larger than $\zeta$, since the Gram matrix $\Gamma$ of the conditional states of $R+1$ such components would obey $\lambda_{\min}(\Gamma)\geq1-R\max_{k\neq l}|\Gamma_{kl}|>0$ by Gershgorin's theorem, which is impossible in a space of dimension at most $R$.

We thus group the good components into clusters $C_1,\ldots,C_{r'}$, the connected components of the graph that links two good components if their values differ by at most $\zeta$. Since values in different clusters differ by more than $\zeta$, we have $r'\leq R$. In a shortest path $j_0,j_1,\ldots,j_L$ in a cluster, the components $j_0,j_2,j_4,\ldots$ are pairwise not linked, since the path could otherwise be shortened, so that $L\leq2R-1$, and any two values in a cluster differ by at most $L\zeta<2R\zeta$. We add the components that are not good to $C_1$, and assign to each cluster $C_i$ its total probability $w_i=\sum_{j\in C_i}\pi_j$ and, as its point $\bm x_i$, the weighted mean of the values of its good components. Since $|b_{\mu,j}|\leq\|B_\mu\|\leq J$, all values and points lie within $2\sqrt pJ$ of each other, so that, with $i(j)$ the cluster of the component $j$, \cref{eq:SmGoodComponents} gives
\begin{equation}
\Delta^2:=\sum_j\pi_j\|\bm b_j-\bm x_{i(j)}\|^2\leq(2R\zeta)^2+4pJ^2\frac{\epsilon^2}{\delta^{*2}}\leq4R^2J^{3/2}\bar\epsilon^{1/2}+4pJ\bar\epsilon,
\label{eq:SmClusterError}
\end{equation}
where we chose $\delta^*=(J\bar\epsilon)^{1/2}$ and $\zeta=J^{3/4}\bar\epsilon^{1/4}$ in the last step. These thresholds vanish for large $N$, but more slowly than $\bar\epsilon$. Hence, $\zeta>2R\delta^*$ for large $N$, the components that are not good have a total probability of at most $\bar\epsilon/J$, and $\Delta$ vanishes for large $N$.

Let $Q_i= \sum_j \ketbra{j}_T$
with $j\in C_i$, where we include in $Q_1$ the eigenvectors with $\pi_j=0$, so that $\sum_iQ_i=\one$. Grouping the components of the probe by cluster gives
\begin{equation}
|\psi\rangle=\sum_{i=1}^{r'}\sqrt{w_i}\,|\Psi_i\rangle,\quad \text{with} \quad |\Psi_i\rangle=\frac{Q_i|\psi\rangle}{\sqrt{w_i}}=\frac1{\sqrt{w_i}}\sum_{j\in C_i}\sqrt{\pi_j}\,|\phi_j\rangle_S|j\rangle_T,
\label{eq:SmFiniteGHZ}
\end{equation}
where the components $|\Psi_i\rangle$ are orthonormal, since the $Q_i$ are orthogonal projectors. This is a superposition of $r'\leq R$ orthonormal components with the weights $w_i$, as the GHZ-like state of \cref{eq:SmGeneralCat}, but at finite $N$ its components need not be eigenstates of the generators. To compare it with \cref{eq:SmGeneralCat}, we define the commuting operators $X_\mu=\sum_ix_{\mu,i}Q_i$ on $T$, for which $X_\mu|\Psi_i\rangle=x_{\mu,i}|\Psi_i\rangle$ and $\|X_\mu\|\leq J$. They act on the probe nearly like the $B_\mu$, since $\sum_\mu\|(B_\mu-X_\mu)\ket{\psi}\|^2=\Delta^2$, and thus nearly like the normalized generators,
\begin{equation}
\|(H_\mu-X_\mu)\ket{\psi}\|\leq\epsilon_\mu'+\Delta.
\label{eq:SmFiniteGHZError}
\end{equation}
Moreover, since the $Q_i$ commute with the $A_\mu$, which act on $S$, we have $\sum_iw_i\|(A_\mu-x_{\mu,i})\ket{\Psi_i}\|^2=\|(A_\mu-X_\mu)\ket{\psi}\|^2\leq(\epsilon_\mu+\Delta)^2$. Together with $\|H_\mu-A_\mu\|\to0$, this shows that, as $N\to\infty$, the components $|\Psi_i\rangle$ become joint eigenstates of the normalized generators with the eigenvalues $\bm x_i$, except for components of vanishing total weight. In this limit, \cref{eq:SmFiniteGHZ} thus becomes a GHZ-like state in the sense of \cref{sec:SmGHZ}, i.e., a superposition of at most $R$ orthonormal components with $G_\mu|\Psi_i\rangle\approx Nx_{\mu,i}|\Psi_i\rangle$.

The QFIM of this GHZ-like state follows from the same calculation as in \cref{eq:SmGeneralCatQfim}. Since the $X_\mu$ are diagonal in the orthonormal components $|\Psi_i\rangle$, we have $\Cov_\psi(\vec X)=\Cov_{\bm w}(\bm x)$, the covariance matrix of the points $\bm x_i$ with the probabilities $w_i$. With \cref{eq:SmCovEstimate}, for $\Lambda=J$, and \cref{eq:SmFiniteGHZError}, we thus obtain
\begin{equation}
\Bigl|\Bigl[\frac{F_Q[\psi]}{4N^2}-\Cov_{\bm w}(\bm x)\Bigr]_{\mu\nu}\Bigr|=\bigl|[\Cov_\psi({\vec H})-\Cov_\psi({\vec X})]_{\mu\nu}\bigr|\leq4J(\bar\epsilon'+\Delta),
\label{eq:SmFiniteGHZQfim}
\end{equation}
which vanishes for large $N$. Hence,
\begin{equation}
F_Q[\psi]=4N^2\Cov_{\bm w}(\bm x)+o(N^2),
\label{eq:SmMainResult}
\end{equation}
which is \cref{eq:GHZQfim} with $r'\leq R$ points. Since the covariance matrix of $r'$ points has rank at most $r'-1\leq R-1$ (\cref{sec:SmPrelim}),
we have $\lambda_R(F_Q)/N^2=o(1)$, which proves the dimension bound for fixed $p$.

The bounds above depend on the probe and the generators only through $N$ and the constants $R$, $p$, and $J$, which means that
for every $c>0$, there is an $N_0(c,R,p,J)$ such that $\lambda_R(F_Q)<cN^2$ for all $N\geq N_0$ and all allowed probes and generators. If $p$ grows with $N$ and \cref{eq:DirectionalLoadBound} holds, we apply this uniform bound to the generators $G_{\bm u_k}$ of the combinations along the orthonormal eigenvectors $\bm u_1,\ldots,\bm u_R$ for the $R$ largest eigenvalues of $F_Q$. These generators satisfy \cref{eq:LoadBound} with the same constant $J$, and their QFIM is $\operatorname{diag}(\lambda_1(F_Q),\ldots,\lambda_R(F_Q))$ by property~(d), which gives an $N_0$ independent of $p$ (for $p<R$, $\lambda_R(F_Q)=0$).

\subsection{Single measurement attaining the QFIM at the Heisenberg scale}

For pure probes, the QFIM can be attained by a single measurement if $\langle\psi|[G_\mu,G_\nu]|\psi\rangle=0$ for all $\mu,\nu$~\cite{ref:MatsumotoPureState,ref:PezzeOptimalMeasurements,ref:RagyCompatibility}. Under \cref{eq:LoadBound}, this condition holds at the Heisenberg scale for every pure probe, since terms on disjoint groups of particles commute, so that the counting of \cref{eq:SmDoubleCounting} gives $\|[G_\mu,G_\nu]\|\leq\sum_{X\cap Y\neq\emptyset}2\|g_{\mu,X}\|\,\|g_{\nu,Y}\|\leq2NJ^2$. Accordingly, a single measurement attains the QFIM of every pure probe up to $o(N^2)$, which we now show with the readout of \cref{sec:SmGHZ}.

For every probe, the expansion~\eqref{eq:Branches} in the common eigenbasis of the commuting $B_\mu$ of \cref{sec:SmBranches} is a GHZ-like state for the commuting generators $NB_\mu$, with the orthonormal components $|\phi_j\rangle_S|j\rangle_T$ and the points $\bm b_j$. We perform the readout of \cref{eq:SmReadoutBasis} in the span of these components, with $|e_0\rangle=|\psi\rangle$, and add the projector onto the orthogonal complement of this span to the outcome $y=0$. By \cref{eq:SmReadoutCfim}, the CFIM of this measurement $\Pi$ for the encoding generated by the $NB_\mu$ is $4N^2\Cov_{\bm\pi}(\bm b)=4N^2\Cov_\psi({\vec B})$. For the actual generators, the derivatives of the outcome probabilities at $\bm\theta=\bm0$, $\partial_\mu p(y)=2\operatorname{Im}\langle\psi|\Pi_yG_\mu|\psi\rangle$, change by at most $2N\sqrt{p(y)}\,\|\Pi_y(H_\mu-B_\mu)\ket{\psi}\|$ by the Cauchy--Schwarz inequality. The vectors with the components $\partial_\mu p(y)/\sqrt{p(y)}$, whose Gram matrix is the CFIM, thus change by at most $2N\epsilon_\mu'$ in Euclidean norm, whereas their norms for the encoding generated by the $NB_\mu$ are at most $2NJ$. The CFIM therefore changes by at most $4N^2[J(\epsilon_\mu'+\epsilon_\nu')+\epsilon_\mu'\epsilon_\nu']$ in each element, and, together with $F_Q[\psi]=4N^2\Cov_\psi({\vec B})+o(N^2)$ from \cref{eq:SmBranchCovariance},
\begin{equation}
F_C[\psi,\Pi]=F_Q[\psi]+o(N^2).
\label{eq:SmJointMeasurement}
\end{equation}
This single measurement thus attains all Heisenberg-scaling directions of the probe with their full $N^2$ prefactors. Under \cref{eq:DirectionalLoadBound}, the same construction for the generators $G_{\bm u_k}$ along the eigenvectors $\bm u_1,\ldots,\bm u_K$ of the $K$ largest eigenvalues of $F_Q$, for any fixed $K$, gives a measurement whose CFIM has $K$ eigenvalues of at least $\lambda_k(F_Q)-o(N^2)$, also if the number of parameters grows with $N$.

\section{Proofs of Theorem~2 and Proposition~1, and saturation of the bounds}
\label{sec:SmPrefactors}

Here, we prove \cref{thm:Amount} and the Schmidt-number bound for pure and mixed probes by relating the QFIM to the purity of their reduced states, show that these bounds are tight, and prove \cref{prop:Mixed}.

Two further properties of the points $\bm x_i$ and weights $w_i$ obtained in \cref{sec:SmMainProof} underlie the discussion of \cref{thm:Amount} in the main text, for pure probes whose Schmidt rank is at most $R$ across every bipartition. First, the points lie within a distance $D$ of each other, up to $o(1)$. Indeed, for a good component $j$ and a unit vector $\bm u$, $\|(A_{\bm u}-\bm u\cdot\bm b_j)\ket{\phi_j}\|\leq\delta^*$, so that $\bm u\cdot\bm b_j$ lies within $\delta^*$ of an eigenvalue of $A_{\bm u}$. By Weyl's inequality, it thus lies within $\delta^*+\|A_{\bm u}-H_{\bm u}\|$ of the interval between the smallest and the largest eigenvalue of $H_{\bm u}$, where $\|A_{\bm u}-H_{\bm u}\|\leq\sqrt p\max_\mu\|A_\mu-H_\mu\|=o(1)$. The same holds for the weighted means $\bm x_i$, so that choosing $\bm u$ along $\bm x_i-\bm x_k$ gives $\|\bm x_i-\bm x_k\|\leq D+o(1)$. Second, the purity $\sum_iw_i^2$ of the weights is not smaller than the purity of the reduced state on $S$, up to $o(1)$. Indeed, in $\Tr\tau^2=\sum_{j,l}\pi_j\pi_l|\langle\phi_j|\phi_l\rangle|^2$, the pairs of components in the same cluster contribute at most $\sum_iw_i^2$, the pairs of good components in different clusters contribute at most $(2\delta^*/\zeta)^2$ by \cref{eq:SmValueOrthogonality}, and all other pairs contribute at most $2\bar\epsilon/J$, so that $\sum_iw_i^2\geq\Tr\tau^2-o(1)$. With \cref{eq:SmClassicalCovDef}, these two properties give $\Tr F_Q[\psi]\leq2D^2N^2(1-\Tr\tau^2)+o(N^2)$ for such probes, as in the main text. The proof below does not rely on this structure and applies to every probe, pure or mixed.

\subsection{Bound in terms of the purity of the reduced states}

We fix $K$ and let $\bm u_1,\ldots,\bm u_K$ be orthonormal eigenvectors of $F_Q[\varrho]$ for its $K$ largest eigenvalues, where we take $\lambda_k=0$ for $k>p$ and assume $K\leq p$ without loss of generality. The generators $G_{\bm u_k}$ obey \cref{eq:LoadBound} with the constant $\sqrt pJ$, or $J$ under \cref{eq:DirectionalLoadBound}. We construct $S|T$, $A_k$, and $B_k$ for them and for $\varrho$ as in \cref{sec:SmBranches} and fix this bipartition and these operators for every pure-state decomposition of $\varrho$ below.

We first bound the variances in a pure state $|\psi\rangle$ in terms of the purity of its reduced state on $S$. Let $|\psi\rangle=\sum_j\sqrt{\pi_j}\,|\phi_j\rangle_S|j\rangle_T$ be its expansion in conditional states with respect to the common eigenbasis of the $B_k$, labeled by $|j\rangle_T$. The conditional states $|\phi_j\rangle$ are normalized but need not be orthogonal and their mixture $\tau=\sum_j\pi_j|\phi_j\rangle\langle\phi_j|$ is the reduced state on $S$, with the purity $\Tr\tau^2=\sum_{i,j}\pi_i\pi_j|\langle\phi_i|\phi_j\rangle|^2$. Since the $A_k$ act on $S$, their variances in $|\psi\rangle$ are those in the mixture $\tau$, which are bounded as
\begin{equation}
\begin{aligned}
\sum_{k=1}^K\Var_\psi(A_k)&{}=\sum_{k=1}^K\Bigl[\sum_j\pi_j\langle\phi_j|A_k^2|\phi_j\rangle-\Bigl(\sum_j\pi_j\langle\phi_j|A_k|\phi_j\rangle\Bigr)^2\Bigr]\\
&{}=\sum_{k=1}^K\sum_j\pi_j\Bigl[\langle\phi_j|A_k^2|\phi_j\rangle-\langle\phi_j|A_k|\phi_j\rangle^2\Bigr]+\frac12\sum_{i,j}\pi_i\pi_j\|\bm z_i-\bm z_j\|^2\\
&{}\leq\sum_{k=1}^K\sum_j\pi_j\langle\phi_j|(A_k-b_{k,j})^2|\phi_j\rangle+\frac{D_A^2}2\sum_{i,j}\pi_i\pi_j\bigl(1-|\langle\phi_i|\phi_j\rangle|^2\bigr)\\
&=\sum_{k=1}^K\|(A_k-B_k)\ket{\psi}\|^2+\frac{D_A^2}2\bigl(1-\Tr\tau^2\bigr),
\end{aligned}
\label{eq:SmConditionalVariance}
\end{equation}
where $D_A$ is the largest difference between two eigenvalues of $A_{\bm v}=\sum_kv_kA_k$ for any unit vector $\bm v\in\mathbb R^K$. In the first line, we used that the $A_k$ act on $S$ and that the states $|j\rangle_T$ are orthonormal. In the second line, we added and subtracted $\sum_j\pi_j\langle\phi_j|A_k|\phi_j\rangle^2$ and wrote the variance of the conditional means $\bm z_j=(\langle\phi_j|A_1|\phi_j\rangle,\ldots,\langle\phi_j|A_K|\phi_j\rangle)^{\mathsf T}$ in the pairwise form of \cref{eq:SmClassicalCovDef}. In the third line, we used that a variance does not exceed the mean squared deviation from any constant, here $b_{k,j}$, and that the difference of the expectation values of an observable in two pure states is at most its eigenvalue spread times their trace distance $\sqrt{1-|\langle\phi_i|\phi_j\rangle|^2}$~\cite{ref:NielsenChuang}. For the unit vector $\bm v$ along $\bm z_i-\bm z_j$, the latter gives $\|\bm z_i-\bm z_j\|=\langle\phi_i|A_{\bm v}|\phi_i\rangle-\langle\phi_j|A_{\bm v}|\phi_j\rangle\leq D_A\sqrt{1-|\langle\phi_i|\phi_j\rangle|^2}$. The last line follows from \cref{eq:SmConditionalError} and the expression for the purity. Since $\|A_{\bm v}-H_{\bm u}\|=o(1)$ for the unit vector $\bm u=\sum_kv_k\bm u_k$, Weyl's inequality moreover gives $D_A\leq D+o(1)$.

We now take any decomposition $\varrho=\sum_\ell p_\ell|\psi_\ell\rangle\langle\psi_\ell|$ into pure states, with the reduced states $\tau_\ell$ of the $|\psi_\ell\rangle$ on $S$. Property~(b), applied to the generators $G_{\bm u_k}$, and the approximation of $H_{\bm u_k}$ by $A_k$ in operator norm, which holds uniformly for all states of the decomposition, give
\begin{equation}
\begin{aligned}
\frac1{N^2}\sum_{k=1}^K\lambda_k\bigl(F_Q[\varrho]\bigr)&\leq4\sum_\ell p_\ell\sum_{k=1}^K\Var_{\psi_\ell}(A_k)+o(1)\\
&\leq4\sum_{k=1}^K\Tr\bigl[\varrho(A_k-B_k)^2\bigr]+2D_A^2\Bigl(1-\sum_\ell p_\ell\Tr\tau_\ell^2\Bigr)+o(1)\\
&\leq2D^2\Bigl(1-\sum_\ell p_\ell\Tr\tau_\ell^2\Bigr)+o(1).
\end{aligned}
\label{eq:SmConvexStrength}
\end{equation}
The second line uses \cref{eq:SmConditionalVariance} and $\sum_\ell p_\ell\|(A_k-B_k)\ket{\psi_\ell}\|^2=\Tr[\varrho(A_k-B_k)^2]$, and the last line uses \cref{eq:SmTwoSidedError} and $D_A\leq D+o(1)$.

\subsection{Bound from the entanglement of formation}

For a bipartition $A|A^c$ of the particles, the entanglement of formation of a state $\varrho$ is the smallest average entanglement entropy of its pure-state decompositions~\cite{ref:BennettMixedStateEntanglement},
\begin{equation}
E_{\mathrm F}^{A|A^c}(\varrho)=\min_{\{p_\ell,\psi_\ell\}}\sum_\ell p_\ell\,S\bigl(\Tr_{A^c}|\psi_\ell\rangle\langle\psi_\ell|\bigr),
\label{eq:SmEoF}
\end{equation}
where $S(\tau)=-\Tr\tau\log_2\tau$ is the von Neumann entropy in bits, and $\EF(\varrho)=\max_AE_{\mathrm F}^{A|A^c}(\varrho)$ is its largest value across all bipartitions, as in the main text. The entanglement entropy bounds the purity of a reduced state $\tau$ of a pure state from below,
\begin{equation}
\Tr\tau^2\geq2^{-S(\tau)},
\label{eq:SmPurityEntropy}
\end{equation}
since the R\'enyi entropy $-\log_2\Tr\tau^2$ does not exceed the von Neumann entropy~\cite{ref:BengtssonZyczkowski}.

To prove the bound in terms of the entanglement of formation, we note that \cref{eq:SmConvexStrength} holds for every pure-state decomposition of $\varrho$, and thus in particular for an optimal decomposition for the bipartition $S|T$, whose average entanglement entropy across $S|T$ is $E_{\mathrm F}^{S|T}(\varrho)$. With the entanglement entropies $E_\ell=S(\tau_\ell)$ of the states $|\psi_\ell\rangle$ of this decomposition across $S|T$, \cref{eq:SmPurityEntropy} and the convexity of $2^{-x}$ give
\begin{equation}
\sum_\ell p_\ell\Tr\tau_\ell^2\geq\sum_\ell p_\ell2^{-E_\ell}\geq2^{-\sum_\ell p_\ell E_\ell}{}=2^{-E_{\mathrm F}^{S|T}(\varrho)}\geq2^{-\EF(\varrho)},
\label{eq:SmJensen}
\end{equation}
where the last step holds because the entanglement of formation across $S|T$ cannot exceed its maximum over all bipartitions. With \cref{eq:SmConvexStrength}, this proves \cref{eq:MasterInequality}.

If the Schmidt number of $\varrho$ is at most $R$ across every bipartition, then $\EF(\varrho)\leq\log_2R$~\cite{ref:TerhalHorodeckiSchmidtNumber}. With the eigenvalues of $F_Q$ ordered decreasingly, $\lambda_1\geq\lambda_2\geq\cdots$, so that $K\lambda_K\leq\sum_{k=1}^K\lambda_k$, \cref{eq:MasterInequality}, i.e., $\sum_{k=1}^K\lambda_k(F_Q[\varrho])\leq2D^2N^2(1-2^{-\EF(\varrho)})+o(N^2)$, then gives
\begin{equation}
K\lambda_K(F_Q)\leq\sum_{k=1}^K\lambda_k(F_Q)\leq2D^2N^2\Bigl(1-\frac1R\Bigr)+o(N^2),
\label{eq:SmTotalStrength}
\end{equation}
which proves \cref{prop:Mixed}(ii), both for the sum of the leading $K$ eigenvalues and for $\lambda_K(F_Q)$.

\subsection{Saturation: joint and individual estimation}

We now show that these bounds are tight. We first consider pure GHZ-like probes, which correspond to joint estimation, and then mixtures of GHZ-like states, which correspond to individual estimation.
For a GHZ-like probe, the two inequalities used in the bound are $\|\bm x_i-\bm x_j\|\leq D$ for $i\ne j$ and $\sum_jw_j^2\geq2^{-\EF(\GHZ_{\bm w})}$. Equal weights on the vertices of a regular simplex saturate both inequalities. Let the points $\bm x_0,\ldots,\bm x_K\in\mathbb R^K$ form a regular simplex with edges of length one, centered at the origin. Associate these vertices with orthonormal single-particle states $|0\rangle,\ldots,|K\rangle$, and define $G_\mu=\sum_n\sum_j(\bm x_j)_\mu|j\rangle_n\langle j|$. The largest difference between two eigenvalues of $G_{\bm u}/N$ is the width of the simplex in the direction $\bm u$, so that $D=1$.
For the GHZ-like state with weights $w_j$ on these $K+1$ components, all distances between different points equal $D$. Thus, from \cref{eq:SmGeneralCatQfim,eq:SmClassicalCovDef} we get:
\begin{equation}
\begin{aligned}
\frac{\Tr F_Q[\GHZ_{\bm w}]}{N^2}&=4\Tr\Cov_{\bm w}(\bm x)\\
&=2\sum_{i,j}w_iw_j\|\bm x_i-\bm x_j\|^2\\
&=2\sum_{i\neq j}w_iw_j\\
&=2\Bigl(1-\sum_jw_j^2\Bigr).
\end{aligned}
\label{eq:SmSimplexTrace}
\end{equation}

Equal weights give the purity $\sum_jw_j^2=1/(K+1)=2^{-\EF(\GHZ_{\bm w})}$, with the entanglement entropy $\EF(\GHZ_{\bm w})=\log_2(K+1)$ and the Schmidt rank $R=K+1$ across every bipartition. By the symmetry of the simplex, $F_Q[\GHZ_{\bm w}]/N^2=[2/(K+1)]\one_K$, thus saturating \cref{eq:MasterInequality}, the Schmidt-number bound, and the bound on the smallest of these $K$ eigenvalues.

Unequal weights on the same simplex show that the entanglement of formation can be arbitrarily small while all $K$ directions keep Heisenberg scaling, at the price of smaller prefactors. On the same simplex, weights $w_0=1-\delta$ and $w_j=\delta/K$ for $j=1,\ldots,K$ give $\Tr F_Q[\GHZ_{\bm w}]/(2N^2)=2\delta-\delta^2(1+1/K)$. For each fixed $0<\delta<1$, all $K$ eigenvalues have Heisenberg scaling, while $\EF(\GHZ_{\bm w})=h(\delta)+\delta\log_2K$ and the eigenvalues of $F_Q[\GHZ_{\bm w}]/N^2$ tend to zero as $\delta\to0$ [\cref{fig:ideas}(c)].

For mixed probes, the bounds are saturated by individual estimation, as opposed to the joint estimation with a pure GHZ-like probe discussed above. Let the levels of each particle contain $L$ groups of $K+1$ orthonormal states $|\ell,j\rangle$, where $\ell=1,\ldots,L$, $j=0,\ldots,K$, and $d\geq L(K+1)$. The $K$ parameters in group $\ell$ couple to the simplex generators $G_{\ell,\mu}=\sum_n\sum_j(\bm x_j)_\mu|\ell,j\rangle_n\langle\ell,j|$. In each group, choose the state $|\GHZ_\ell\rangle=(K+1)^{-1/2}\sum_{j=0}^K|\ell,j\rangle^{\otimes N}$. Estimating the parameters of each group individually, with $|\GHZ_\ell\rangle$ in a fraction $1/L$ of the runs, is equivalent to using in every run their equal mixture $\varrho_L=L^{-1}\sum_{\ell=1}^L|\GHZ_\ell\rangle\langle\GHZ_\ell|$.

Every pure state in a decomposition of $\varrho_L$ lies in its support and is thus a superposition $\sum_\ell c_\ell|\GHZ_\ell\rangle$. Across every bipartition, the product states labeled by $(\ell,j)$ are orthonormal on both sides, so that the squared Schmidt coefficients of this superposition are $|c_\ell|^2/(K+1)$, each $K+1$ times. Its Schmidt rank is thus at least $K+1$, and its entanglement entropy is $\log_2(K+1)-\sum_\ell|c_\ell|^2\log_2|c_\ell|^2\geq\log_2(K+1)$, with equality for the components $|\GHZ_\ell\rangle$. For every $N\geq2$, $\varrho_L$ thus has the Schmidt number $R=K+1$ and the entanglement of formation $\log_2(K+1)$ across every bipartition, so that $\EF(\varrho_L)=\log_2(K+1)$.

The points corresponding to the levels $|\ell,j\rangle$ form simplices in mutually orthogonal subspaces of the parameter space. Their distances are one within a group and $\sqrt{K/(K+1)}$ between groups.
The maximum distance is therefore still $D=1$.

The encoding only multiplies the product states $|\ell,j\rangle^{\otimes N}$ by phases, so each state $|\GHZ_\ell\rangle$ remains in its group of levels and depends only on that group's parameters. The readout of \cref{sec:SmGHZ}, performed in the union of the GHZ-like bases of the $L$ groups, thus identifies the group $\ell$ with probability $1/L$ for all $\bm\theta$ and, conditioned on this outcome, attains the QFIM of $|\GHZ_\ell\rangle$. The resulting CFIM is a direct sum over the groups. Together with the convexity of the QFIM and $F_C[\varrho_L,\Pi]\leq F_Q[\varrho_L]$, this shows that
\begin{equation}
\begin{aligned}
F_Q[\varrho_L]&=\frac1L\bigoplus_{\ell=1}^L\frac{2N^2}{K+1}\,\one_K=\frac{2N^2}{L(K+1)}\,\one_{LK}.
\end{aligned}
\label{eq:SmSimplexMixtureQfim}
\end{equation}

For fixed $K$ and $L$, all $LK$ Heisenberg-scaling eigenvalues have prefactor $2/[L(K+1)]$, and these prefactors sum to $\Tr F_Q[\varrho_L]/N^2=2K/(K+1)=2D^2(1-1/R)$. The mixture thus saturates \cref{eq:MasterInequality}, \cref{eq:SmTotalStrength}, and the bound on $\lambda_{LK}(F_Q[\varrho_L])$ exactly, for every $N\geq2$, with more directions than the $R-1=K$ of a pure probe. Increasing $L$ increases this number without changing the Schmidt number, entanglement of formation, or the sum $\Tr F_Q[\varrho_L]/N^2$. This number of directions is consistent with \cref{prop:Mixed}(i), since the reduced state of every nonempty proper group $A$ of particles is the equal mixture of the $L(K+1)$ orthogonal states $|\ell,j\rangle^{\otimes|A|}$, so that $\Rmarg(\varrho_L)=L(K+1)$.

For $K=1$, the states $|\GHZ_\ell\rangle$ are GHZ states on $L$ different pairs of levels, with $|\ell,0\rangle=|2\ell-2\rangle$ and $|\ell,1\rangle=|2\ell-1\rangle$, and $\varrho_L$ is the mixture~\eqref{eq:GHZMixture} of the main text, where $L$ is denoted by $K$. It has Schmidt number two, $L$ eigenvalues $N^2/L$, and $\Rmarg=2L$. For arbitrary probabilities $p_\ell$, the same argument gives $F_Q=\bigoplus_\ell p_\ell\,[2N^2/(K+1)]\,\one_K$, with $K$ eigenvalues $2p_\ell N^2/(K+1)$ for each group $\ell$.

Individual estimation of $K$ parameters with the mixture~\eqref{eq:GHZMixture}, whose QFIM is $F_Q[\varrho_K]=(N^2/K)\one_K$, can thus be compared with joint estimation, in which every run uses the GHZ-like state~\eqref{eq:GHZ} with the equal weights $w_j=1/(K+1)$ on the levels $|0\rangle,\ldots,|K\rangle$. We consider the generators $G_\mu=\sum_n\sum_jx_{\mu,j}|j\rangle_n\langle j|$, where the points $\bm x_j$ form the regular simplex above with edges of length $D=\sqrt{(K+1)/2}$, e.g., with the eigenvalues
\begin{equation}
x_{\mu,j}=\frac1{\sqrt2}\cos\Bigl(\frac{2\pi\mu j}{K+1}-\frac\pi4\Bigr),\qquad\mu=1,\ldots,K,\quad j=0,\ldots,K.
\label{eq:SmJointEigenvalues}
\end{equation}
Since the sums over $j$ run over full periods, $\bar{\bm x}=\bm0$, and the product formula for cosines gives $\Cov_{\bm w}(\bm x)=\one_K/4$, as only the terms with $\mu=\nu$ survive. In \cref{eq:SmJointEigenvalues}, $x_{\mu,j}=\pm1/2$ for $K=1$ and $K=3$. More generally, whenever $K+1$ is a power of two, the simplex can be rotated to give $x_{\mu,j}=\pm1/2$ (from a Walsh--Hadamard matrix), so each $\theta_\mu$ is the relative phase between the $+$ and $-$ levels [\cref{fig:comparison}(b)]. By \cref{eq:SmGeneralCatQfim}, $F_Q[\GHZ_{\bm w}]=N^2\one_K$ for every $K$, so that every direction has the strength of a GHZ state, whereas the $K$ directions of individual estimation share this strength.

\subsection{Mixed probes and proof of Proposition~1}
\label{sec:SmMixed}

We now collect the proofs of the statements on mixed and noisy probes in \cref{prop:Mixed}. Part~(ii) of \cref{prop:Mixed} was proved above, where we also showed that individual estimation saturates it. Parts~(i) and~(iii) follow from \cref{thm:Main}, applied to a purification of the probe and to a nearby pure state, respectively.

\emph{Part~(i).} We purify $\varrho$ by a state $|\Psi\rangle$ with one additional party $\mathcal E$. Every bipartition separates a nonempty group $A$ of original particles, possibly all of them, from the remaining particles and $\mathcal E$, and the Schmidt rank of $|\Psi\rangle$ across it is $\rank\varrho_A$. The entanglement dimensionality of the purification is thus $\Rmarg(\varrho)\leq R$. Since the generators act only on the original particles, \cref{eq:LoadBound} still holds, and property~(c) gives $F_Q[\varrho]\leq F_Q[\Psi]$, so that the ordered eigenvalues of $F_Q[\varrho]$ are bounded by those of $F_Q[\Psi]$. \Cref{thm:Main}, whose proof allows different local dimensions, applied to $|\Psi\rangle$ with $(N+1)^2/N^2\to1$, then yields at most $R-1$ eigenvalues that grow as $N^2$, also for a growing number of parameters under \cref{eq:DirectionalLoadBound}.

\emph{Part~(iii).} This part expresses the continuity of the QFI in the state~\cite{ref:AugusiakAsymptoticEntanglement,ref:RezakhaniQFIContinuity}, which we use in the following simple form for standard deviations. Let $|\phi\rangle$ be a pure target state with the fidelity $F=\langle\phi|\varrho|\phi\rangle$, and let $P_\phi=|\phi\rangle\langle\phi|$. For an observable $Y$ whose largest and smallest eigenvalues differ by at most $D_Y$, and for $\bar y=\langle\phi|Y|\phi\rangle$, we split $\sqrt\varrho$ into $P_\phi\sqrt\varrho$ and $(\one-P_\phi)\sqrt\varrho$, whose squared Hilbert--Schmidt norms are $F$ and $1-F$. The triangle inequality then gives
\begin{equation}
\sqrt{\Var_\varrho(Y)}\leq\|(Y-\bar y)\sqrt\varrho\|_2\leq\sqrt{F\Var_\phi(Y)}+D_Y\sqrt{1-F}\leq\sqrt{\Var_\phi(Y)}+D_Y\sqrt{1-F},
\label{eq:SmFidelityContinuity}
\end{equation}
where we used $P_\phi(Y-\bar y)^2P_\phi=\Var_\phi(Y)P_\phi$ and $\|Y-\bar y\|\leq D_Y$. We apply this to $Y=G_{\bm u}$, for which $D_Y\leq DN$, with unit vectors $\bm u$ in the subspace $V$ orthogonal to the eigenvectors of $F_Q[\phi]$ for its $R-1$ largest eigenvalues. The Courant--Fischer theorem and property~(c) then give
\begin{equation}
\begin{aligned}
\sqrt{\lambda_R\bigl(F_Q[\varrho]\bigr)}&\leq\max_{\bm u\in V}\sqrt{\bm u^{\mathsf T}F_Q[\varrho]\bm u}\leq\max_{\bm u\in V}2\sqrt{\Var_\varrho(G_{\bm u})}\\
&\leq\max_{\bm u\in V}2\sqrt{\Var_\phi(G_{\bm u})}+2DN\sqrt{1-F}=\sqrt{\lambda_R\bigl(F_Q[\phi]\bigr)}+2DN\sqrt{1-F}.
\end{aligned}
\label{eq:SmFidelityRobustness}
\end{equation}
If $\phi$ has entanglement dimensionality at most $R$, the uniform bound of \cref{thm:Main} gives $\lambda_R(F_Q[\phi])/N^2=o(1)$, uniformly in the number of parameters under \cref{eq:DirectionalLoadBound}. Hence $\lambda_R(F_Q[\varrho])/N^2\leq4D^2(1-F)+o(1)$, which proves part~(iii). Conversely, if $K$ eigenvalues of $F_Q[\varrho]$ exceed $cN^2$, every pure state of entanglement dimensionality at most $K$ has the fidelity $F\leq1-c/(4D^2)+o(1)$ with the probe.

\end{document}